\pdfoutput=1
\PassOptionsToPackage{scaled=0.8}{inconsolata}
\PassOptionsToPackage{dvipsnames}{xcolor}

\documentclass[sigplan,10pt,nonacm]{acmart}\def\UseACMTemplate{1}
\newenvironment{txtblock}{}{}
\makeatletter
\def\@parfont{\itshape}
\makeatother

\usepackage{main}

\usepackage{acmart-taps}
\usepackage{framed}
\usepackage{colortbl}
\usepackage{cleveref}

\usepackage{graphicx}
\definecolor{B}    {HTML}{000000}   %
\definecolor{B2}   {HTML}{003399}   %
\definecolor{Bv}   {HTML}{0000EB}   %
\definecolor{R}    {HTML}{c9171e}
\definecolor{R2}   {HTML}{d7003a}
\definecolor{INK}  {HTML}{595857}
\definecolor{Y}    {HTML}{f1c40f}
\definecolor{G}    {HTML}{009a00}
\definecolor{GRAY} {HTML}{808080}
\definecolor{MAUVE}{HTML}{9400D1}
\definecolor{crimson}{rgb}{0.86, 0.08, 0.24}
\definecolor{royalblue}{RGB}{65, 105, 225}

\usepackage{amsmath,amsfonts}    %
\usepackage{mathtools}
\usepackage{bm}
\usepackage{amsthm}
\usepackage{pifont}%

\usepackage{array}      %
\usepackage{booktabs}
\usepackage{colortbl}
\usepackage{multirow}
\usepackage{tabu}       %

\usepackage{url, hyperref}                  %
\hypersetup{
    colorlinks, linkcolor=royalblue, citecolor=royalblue, urlcolor=royalblue,
    allcolors=royalblue,
    breaklinks=true,
    pdfborder={0 0 0}}

\usepackage{enumitem}                       %
\usepackage{lipsum}                         %
\usepackage[plain]{algorithm}       		%
\floatstyle{plaintop}
\usepackage{algpseudocode}
\algrenewcommand{\alglinenumber}[1]{{\scriptsize\bfseries\ttfamily\color{R}#1}}
\floatstyle{plaintop}
\restylefloat{algorithm}

\usepackage{xpatch}%
\makeatletter
\xpatchcmd{\algorithmic}{\ALG@tlm\z@}{\ALG@tlm\z@\leftmargin 10pt}{}{}
\makeatother

\usepackage{listings}						%
\usepackage{caption, subcaption}            %
\usepackage{setspace}                       %

\usepackage{soul}%

\colorlet{shadecolor}{royalblue!15}
\usepackage{framed}

\ifx\UseACMTemplate\undefined
\else

\fi

\ifx\UseIEEETemplate\undefined
\else

\fi

\usepackage{comment}

\usepackage{tikz}
\usetikzlibrary{positioning}        %
\usetikzlibrary{shapes.multipart}   %
\usetikzlibrary{shapes.geometric}   %
\usetikzlibrary{arrows}
\usetikzlibrary{arrows.meta}        %
\usetikzlibrary{decorations.text}
\usetikzlibrary{decorations.pathreplacing}
\usepgflibrary{decorations.markings}
\usetikzlibrary{backgrounds}
\usetikzlibrary{patterns}
\usetikzlibrary{fit}
\usetikzlibrary{shadows.blur}
\usetikzlibrary{shapes.symbols}

\usepackage{wrapfig}

\definecolor{BrandPrimary}{HTML}{4169E1}
\definecolor{BrandDark}{HTML}{1F3A93}
\definecolor{BrandMid}{HTML}{7B9FE8}
\definecolor{BrandLight}{HTML}{E9EFFC}
\definecolor{BrandOrange}{HTML}{CF7430}
\definecolor{BrandViolet}{HTML}{6B4C9A}
\definecolor{BrandGreen}{HTML}{2C8C6B}

\definecolor{shadecolor}{HTML}{E9EFFC}

\definecolor{CornflowerBlue}{RGB}{100,149,237}

\colorlet{HLCOLOR}{B}
\colorlet{TableAltColor}{gray!20}

\newcommand{\sysname}{\mbox{RECEM}}
\newcommand{\thiswork}{\sysname}

\copyrightyear{2027}
\acmYear{2027}
\setcopyright{none}
\acmConference[PPoPP '27]{The 32nd ACM SIGPLAN Annual Symposium on Principles and Practice of Parallel Programming}{March 20--24, 2027}{Salt Lake City, UT, USA}
\acmBooktitle{The 32nd ACM SIGPLAN Annual Symposium on Principles and Practice of Parallel Programming (PPoPP '27), March 20--24, 2027, Salt Lake City, UT, USA}

\usepackage{listings}
\usepackage{color}
\definecolor{codegreen}{rgb}{0,0.6,0}
\definecolor{codegray}{rgb}{0.5,0.5,0.5}
\definecolor{codepurple}{rgb}{0.58,0,0.82}
\definecolor{backcolour}{rgb}{0.95,0.95,0.92}
 \usepackage{xcolor}
\usepackage{listings}
\usepackage{caption}

\DeclareRobustCommand*\circled[1]{%
  \tikz[baseline=(char.base)]{
    \node[
      shape=circle,
      draw=BrandPrimary,
      fill=white,
      inner sep=1.3pt
    ] (char) {\textcolor{BrandPrimary}{#1}};
  }%
}

\DeclareRobustCommand*\circledwhite[1]{\tikz[baseline=(char.base)]{
            \node[shape=circle,fill=BrandPrimary,inner sep=1.3pt] (char) {\textcolor{white}{#1}};}}

\definecolor{codeblue}{RGB}{35,80,145}
\definecolor{codegreen}{RGB}{40,120,80}
\definecolor{codered}{RGB}{150,55,55}
\definecolor{codegray}{RGB}{110,110,110}
\definecolor{codebg}{RGB}{248,248,248}
\definecolor{codeframe}{RGB}{190,190,190}

\usepackage{caption}

\makeatletter
\ifcase\ACM@format@nr
\relax %
\or %
  \def\@authorfont{\large\sffamily}
  \def\@affiliationfont{\small\normalfont}
\or %
\or %
  \def\@authorfont{\LARGE\sffamily}
  \def\@affiliationfont{\large}
\or %
  \def\@authorfont{\LARGE}
  \def\@affiliationfont{\small}
\or %
  \def\@authorfont{\normalsize\normalfont}
  \def\@affiliationfont{\normalsize\normalfont}
\or %
  \def\@authorfont{\Large\normalfont}
  \def\@affiliationfont{\normalsize\normalfont}
\or %
  \def\@authorfont{\bfseries}
  \def\@affiliationfont{\mdseries}
\or %
  \def\@authorfont{\bfseries}
  \def\@affiliationfont{\mdseries}
\or %
  \def\@authorfont{\LARGE}
  \def\@affiliationfont{\large}
\or %
  \def\@authorfont{\large\sffamily}
  \def\@affiliationfont{\small\normalfont}
\fi
\makeatother

\crefname{lstlisting}{Listing}{Listings}
\Crefname{lstlisting}{Listing}{Listings}

\begin{document}

\title{Pushing the Stencil Frontier with Repurposed Tensor Memory}

\author{Lingqi Zhang}
\affiliation{\institution{RIKEN Center for Computational Science}
\city{Kobe}\country{Japan}}
\email{lingqi.zhang@riken.jp}

\author{Yuhao Guo}
\affiliation{\institution{University of South Florida}
\city{Tampa}\state{FL}\country{USA}}
\email{yuhaog@usf.edu}

\author{Chen Zhuang}
\affiliation{\institution{Institute of Science Tokyo}
\city{Tokyo}\country{Japan}}
\affiliation{\institution{RIKEN Center for Computational Science}
\city{Kobe}\country{Japan}}
\email{chen.zhuang@riken.jp}

\author{Du Wu}
\affiliation{\institution{Institute of Science Tokyo}
\city{Tokyo}\country{Japan}}
\affiliation{\institution{RIKEN Center for Computational Science}
\city{Kobe}\country{Japan}}
\email{du.wu@riken.jp}

\author{Sheng Di}
\affiliation{\institution{Argonne National Laboratory}
\city{Lemont}\state{IL}\country{USA}}
\email{sdi1@anl.gov}

\author{Yicheng Tu}
\affiliation{\institution{University of South Florida}
\city{Tampa}\state{FL}\country{USA}}
\email{tuy@usf.edu}

\author{Jiajun Huang}
\authornote{Corresponding authors.}
\affiliation{\institution{University of South Florida}
\city{Tampa}\state{FL}\country{USA}}
\email{jiajunhuang@usf.edu}

\author{Mohamed Wahib}
\authornotemark[2]
\affiliation{\institution{RIKEN Center for Computational Science}
\city{Kobe}\country{Japan}}
\email{mohamed.attia@riken.jp}

\renewcommand{\shortauthors}{L. Zhang et al.}

\begin{abstract}

AI workloads are reshaping GPU architectures, filling them with
specialized components that scientific applications struggle to
exploit. We show that one such component, NVIDIA Blackwell's Tensor
Memory (TMEM), a software-managed on-chip memory built for Tensor
Core pipelines, can be repurposed as a general-purpose memory tier
that pushes the temporal-blocking frontier of GPU stencils. This
repurposing is non-trivial: TMEM's performance outside Tensor Core
pipelines is uncharacterized, and its asynchronous, collective,
shape-constrained interface defeats shared-memory intuition. We first characterize TMEM
from a CUDA-core perspective, measuring transfer latency and sustained
throughput, and identify collective
TMEM--register transfers as the only practical data path. Based on
these findings, we propose \thiswork{}, a Register-Centered Execution
Model that treats TMEM as a software-managed extension of register
capacity: inactive live state resides in TMEM, while registers hold
only the active working set, on which CUDA cores perform all
computation. Applied to temporally blocked stencils, whose
state-of-the-art implementations are bounded by register capacity,
\thiswork{} enables deeper temporal blocking {or}
greater occupancy.
On eight representative 2D and 3D stencils on NVIDIA GB200, the best
\thiswork{} realization outperforms the strongest eligible state-of-the-art
implementation in {15} of 16 FP32/FP64 comparisons. It achieves geometric-mean
speedups of {$2.08\times$} in FP32 and {$1.53\times$} in FP64, with maximum
speedups of {$3.79\times$} and {$2.36\times$}, respectively.
{The code is available at
\url{https://github.com/neozhang307/PPoPP27-RECEM}.}

\end{abstract}

\keywords{Stencil, Tensor Memory, Parallel Algorithms, Performance Optimization
}

\maketitle

\section{Introduction}
\label{sec:intro}
\label{sec:introduction}

\begin{figure}[t]
\centering
\includegraphics[width=\columnwidth]
{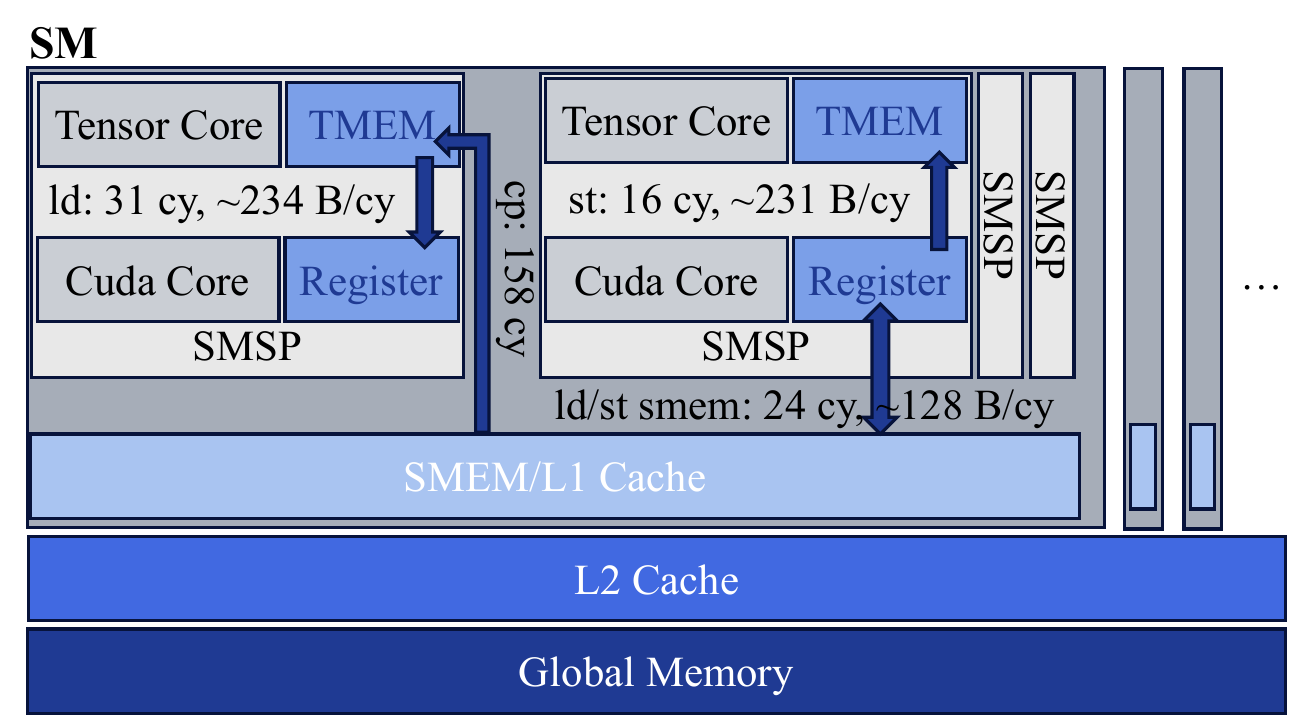}
\caption{NVIDIA Blackwell GPU architecture overview; annotations
are our measurements (\Cref{sec:tmem_characterization}), per SMSP
for TMEM and per SM for SMEM. SMSP: SM sub-partition; TMEM: Tensor
Memory; SMEM: shared memory.}
\label{fig:arch_blackwell}
\end{figure}

Artificial-intelligence workloads are reshaping GPU architecture:
successive generations add matrix engines, AI-oriented
data-movement mechanisms, and dedicated {sub-memory systems}~\cite{nvidia2017v100,nvidia2020ampere,nvidia2022hopper,nvidia2024blackwell}.
These components target AI pipelines but occupy the same
silicon on which {{high-performance computing} {(HPC)}} applications run. Whether non-AI
workloads can exploit them is now a pressing question for
HPC.

Most attempts map non-AI kernels onto Tensor
Cores{~\cite{dasp,lorastencil,convstencil}}, the component with the
largest arithmetic throughput. Faster arithmetic, however, helps
only when arithmetic is the bottleneck: many {{HPC}} kernels
are memory-bound and run on CUDA cores, the GPU's general-purpose
engine, so Tensor-Core mappings deliver limited end-to-end
benefit~\cite{tcmb}. {Finding novel ways to use hardware components designed primarily for AI workloads for such memory-bound kernels becomes desirable, yet also challenging}. {To that end}, we argue
for a \emph{bottleneck-driven} methodology for repurposing AI
hardware:
(1)~characterize the component from the perspective of the target
execution pipeline, (2)~eliminate the mechanisms that are
ineffective in that setting, and {(3)~match the remaining capabilities to bottlenecks that conventional tiers cannot sustain, while retaining
those tiers outside such regimes.}

NVIDIA Blackwell supplies a new candidate. Tensor Memory (TMEM) is
a software-managed on-chip {memory} introduced for
fifth-generation Tensor Core
execution~\cite{nvidia2025ptx,nvidia2024blackwell}. Each SM exposes
256~{KiB} of TMEM, a capacity larger than shared memory, and as our
characterization shows (\Cref{sec:tmem_characterization}),
collective TMEM--register transfers can sustain up to $8\times$
{the} shared-memory bandwidth. CUDA cores, however, compute exclusively
on register operands: TMEM is not {in the} operand space. {In addition{,}} the use {and behavior} of TMEM outside
Tensor Core pipelines is neither documented nor
characterized. Repurposing TMEM thus raises three
research questions, each coupled with its own challenge.

\textbf{RQ1 (capability):} \emph{{What} performance does TMEM offer
when driven directly by CUDA cores, and which of its mechanisms are
practical?} {Existing} characterizations
are MMA-centric~\cite{blkwellbench}, {and} vendor documentation specifies
the interface but not its performance~\cite{nvidia2025ptx}{.}
TMEM's lane--column layout, restricted collective shapes, and
asynchronous issue-and-wait semantics mean that intuition from
shared memory does not transfer.

{\textbf{RQ2 (execution model):} \emph{How can an asynchronous,
collectively accessed, and shape-constrained {memory} tier increase
effective register capacity without introducing prohibitive overhead?}
To our knowledge, no existing execution model addresses this problem effectively. The only efficient
interface to TMEM is through collective register--TMEM transfers, which
restricts its use to storing temporarily inactive register state. A naive
design, however, can erase the potential benefit{. In-flight} transfers retain
staging registers until completion, the 31-cycle access latency can stall
dependent computation, and pipelining multiple transfers increases the
combined register footprint of the overlapping stages.}

\textbf{RQ3 (application):} \emph{{Which} workload bottleneck matches
these capabilities, and does repurposed TMEM outperform well-tuned
designs on conventional tiers?} {Answering this requires reshaping the target algorithm to satisfy TMEM's access constraints while balancing its capacity and transfer
cost against conventional tiers.}

We answer these three questions with \thiswork{}, a
\emph{register-centered execution model} for repurposing TMEM in
CUDA-core workloads. As \emph{methodology} (RQ1), \thiswork{}
builds on a CUDA-core-perspective characterization of TMEM that
eliminates its ineffective mechanisms. As a \emph{framework} (RQ2),
\thiswork{} keeps computation on active, register-resident state
while inactive-but-live state retires to a {back-end memory} tier
instantiated by registers, shared memory, or TMEM.

Our use case, temporally blocked stencils, supplies the matching
bottleneck. Stencils are widely used in numerical solvers and are
commonly
memory-bound~\cite{doi:10.1137/070693199,10.1145/2751205.2751240}.
Temporal blocking reduces device-memory traffic by advancing
multiple time steps on chip, but deeper blocking multiplies live
intermediate state{.} PERKS caches iterative state in otherwise idle
registers and shared memory~\cite{zhangperks}, {while} EBISU devotes
minimum-occupancy resources to larger tiles and deeper
blocking~\cite{ebisu}{. Both} remain bounded by register and
shared-memory capacity (\Cref{sec:stencil-temporal-blocking}). The temporal-blocking
frontier is today an on-chip resource frontier,{ which TMEM can extend.}

As \emph{application} (RQ3), we apply \thiswork{} to this use case,
streaming (N.5D) temporal blocking: the active window stays in
registers, carry state streams through {the back-end} memory tier, {instantiated here with} TMEM, while all stencil arithmetic remains on CUDA cores.
{The execution model makes no stencil-specific assumption. It applies
to any CUDA-core kernel whose live state exceeds the register budget
and is accessed in a statically known order.} {We evaluate \thiswork{} on
stencils} {because register capacity sets their temporal-blocking
frontier.}

This paper makes the following contributions:
{\setlength{\leftmargini}{10 pt}
\begin{itemize}
    \item \textbf{A bottleneck-driven characterization of Tensor
    Memory from the CUDA-core perspective (RQ1;
    \Cref{sec:tmem_characterization}).}
    We quantify transfer latency, sustained bandwidth, {and} access-shape
    effects{. We also} identify collective
    TMEM--register {transfers} as the only practical data path and
    distill seven programming constraints for CUDA-core use.

    \item \textbf{A characterization-derived execution model (RQ2;
    \Cref{sec:execution-model}).}
    \thiswork{} treats TMEM as a software-managed extension of {the
    register file. A per-slot state machine defines legal data movement,
    a register-cost model accounts for each schedule, and the same
    interface} admits register- and shared-memory-backed
    instantiations.

    \item \textbf{TMEM-backed temporal blocking (RQ3;
    \Cref{sec:stencil-temporal-blocking}).}
    We instantiate \thiswork{} in a highly optimized streaming
    stencil implementation whose feasible space strictly contains
    the register-only one, with stencil arithmetic on CUDA cores
    rather than Tensor Cores.

    \item \textbf{Performance and applicability boundary (RQ3;
    \Cref{sec:eval}).}
    On eight representative 2D and 3D stencils on NVIDIA GB200, the
    best \thiswork{} realization outperforms the strongest eligible
    state-of-the-art implementation in {15} of 16 FP32/FP64 comparisons,
    with geometric-mean speedups of {$2.08\times$} in FP32 and
    {$1.53\times$} in FP64 and maximum speedups of {$3.79\times$} and
    {$2.36\times$}, respectively. Comparing independently optimized register-,
    shared-memory-, and TMEM-backed variants shows TMEM wins when
    register capacity excludes better configurations, while
    registers remain preferable when TMEM movement cannot be
    amortized by computation.
\end{itemize}
}

\section{Characterizing Tensor Memory: A CUDA-core perspective}\label{sec:tmem_characterization}

Tensor Memory is designed for Tensor Core pipelines, and existing work has primarily microbenchmarked it within this context~\cite{blkwellbench}. In this section, we instead ask: \emph{what performance does TMEM provide when directly accessed by CUDA cores?} Answering this question allows us to derive effective ways to use TMEM beyond its original role.

\subsection{Background: GPU Architecture}

\Cref{fig:arch_blackwell} shows the NVIDIA Blackwell GPU
architecture. A GPU contains multiple Streaming Multiprocessors (SMs)~\cite{nvidia2024blackwell},
each partitioned into four SM subpartitions~\cite{nvidia_profiling_guide} (SMSPs) with independent
warp scheduler, register-file partitions, and execution pipelines.
Blackwell additionally introduces Tensor Memory (TMEM), dedicated
on-chip memory for fifth-generation Tensor Core operations. TMEM
stores accumulators directly and can also hold operand A, reducing
register-file pressure. On SM100, each CTA addresses TMEM as
128 lanes by 512 columns of 32-bit cells. TMEM is dynamically
allocated in units of 32 columns. {Each warp accesses only 32 of the
128 lanes, so four warps cover all lanes.}

TMEM is explicitly managed through PTX:
{\setlength{\leftmargini}{10 pt}
\begin{itemize}
  \item \texttt{tcgen05.\{ld,st\}.sync.aligned.<shape>.<num>.b32}: load/store
        TMEM into registers{. We} use \texttt{\{ld/st\}.issue} in the following sections.
  \item \texttt{tcgen05.wait::\{ld,st\}.sync.aligned}: wait for the
        \textit{asynchronous} load or store to complete. We use \texttt{\{ld/st\}.wait} in the following sections.
\end{itemize}
}
The use of \texttt{sync} in the load and store instruction names can
be misleading, because completion still requires an explicit
\texttt{wait} instruction. The \texttt{<shape>} field specifies the
TMEM access shape, {while} \texttt{<num>} specifies the {number of
shape units transferred} by the instruction. This work studies TMEM as
an additional memory tier for retaining and exchanging
iterative stencil state.

{TMEM is not specific to Blackwell. NVIDIA's next-generation Rubin
architecture retains Tensor Memory and enlarges it from 512 to 576
columns~\cite{nvidia2026rubin,cutlass}.}
{Note that} AMD CDNA~4
provides analogous vector and matrix execution resources, {while}
the TMEM interface studied here is specific to {NVIDIA GPUs}
\cite{amd2025cdna4}.

\subsection{Performance Characterization}

We use established GPU microbenchmarking methodologies
\cite{zhangbench,benchvolkov,benchwong,benchmei} to characterize
TMEM. Our study focuses on three properties relevant to direct
CUDA-core use: instruction latency, peak bandwidth, and the
TMEM access configurations required to sustain that bandwidth.
We additionally microbenchmark warp shuffle and shared memory
(SMEM) as conventional on-chip data-movement baselines. {All
measurements in this section use one B300 GPU. Repeating the TMEM
latency and throughput sweeps on GB200 yields cycle-identical results.}

\subsubsection{Latency}
\begin{figure}[t]
\centering
\includegraphics[width=\columnwidth]{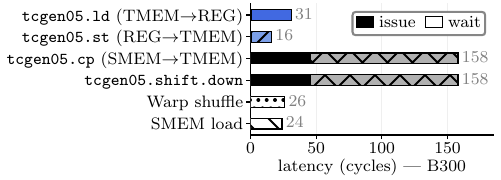}
\caption{End-to-end latency of on-chip data-movement operations;
dark segments are the issue latency of the asynchronous TMEM
operations (\texttt{32x32b} shape).}
\label{fig:onchip-latency}
\end{figure}

We measure TMEM load latency using a pointer-chasing-style dependent
address chain~\cite{benchmei}, where each load determines the address of the subsequent
load, preventing instruction-level overlap. Note that we distinguish the instruction
\emph{issue latency} from the end-to-end \emph{issue-and-wait
latency}. We measure store latency using a store followed immediately
by an explicit completion wait.
{Because the store measurement does not enforce a dependency chain,
store completion can partially overlap with independent operations{, so
the measurement}}
may {underestimate} the effective store {latency}. The reported
latencies are averaged over multiple operations to {amortize timing}
overhead.
As shown in~\Cref{fig:onchip-latency}, the latencies of TMEM load
and store operations are comparable to those of warp shuffle and
shared-memory loads. In contrast, \texttt{tcgen05.cp} {and \texttt{tcgen05.shift.down}
incur substantially higher latency. Here, \texttt{tcgen05.cp}} copies
data from SMEM to TMEM, {while} \texttt{tcgen05.shift.down}
moves data across all 128 TMEM lanes so that threads can access
values from other lanes. We hypothesize that
this overhead arises from their reliance on the shared-memory/TMUX
data path and additional synchronization. Due to their high overhead, we exclude these instructions from the following study and discussion.

\begin{figure}[t]
\centering
\includegraphics[width=\columnwidth]
{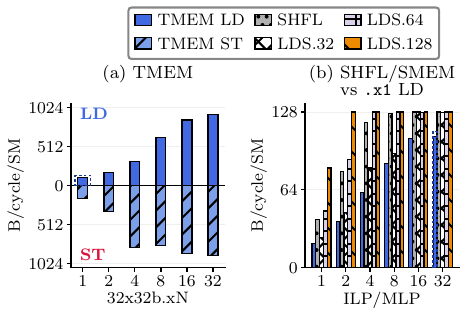}
\caption{B300 on-chip throughput versus operation multiplicity at
eight warps per SM: (a) TMEM \texttt{32x32b.xN}, loads up and stores
mirrored down; (b) SHFL and shared-memory LDS. Separate y-scales.}
\label{fig:throughput_heatmap}
\end{figure}

\begin{table*}[t]
\centering
\caption{Mapping TMEM constraints to RECEM design decisions.}
\label{tab:tmem-recem}
\small
\renewcommand{\arraystretch}{1.15}

\begin{tabular}{
  p{0.3\textwidth}
  p{0.24\textwidth}
  p{0.40\textwidth}
}
\hline
\textbf{TMEM Constraints} &
\textbf{RECEM Design Decisions} &
\textbf{Realizations} \\
\hline

\circled{1} Restricted SMEM--TMEM transfer;

\circled{2} Restricted inter-thread data sharing;

\circled{3} Restricted inter-warp data sharing
&
\circledwhite{1} {Register-centric execution;}

\circledwhite{2} Use TMEM as a {back-end} memory tier;

&
\textbf{\Cref{sec:state-semantics}:} Keep active slots in registers for computation.
Only inactive slots are transferred between registers and TMEM.
\\
\hline

\circled{4} Constrained TMEM access shapes;

\circled{5} Sufficient packing required
&
\circledwhite{3} Decouple the compute layout from the TMEM layout
&
\textbf{\Cref{sec:capacity-dataflow}:}
Separate TMEM transfer from computation and analyze each phase independently. This yields the slot count needed to saturate TMEM.%
\\
\hline

\circled{6} Non-trivial access latency{;}

\circled{7} Explicit asynchronous semantics
&
\circledwhite{4} Overlap TMEM accesses with useful computation
&
\textbf{\Cref{sec:scheduling}: }{Use} software pipelining or hardware warp scheduling.
\\
\hline
\end{tabular}
\vspace{-10pt}
\end{table*}

\subsubsection{Bandwidth}
\begin{figure}[t]
\centering
\includegraphics[width=\columnwidth]{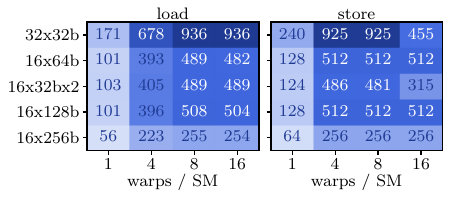}
\caption{TMEM load and store bandwidth (B/cycle/SM) across warp counts
on one B300 SM. For each access shape and warp count, the cell retains
the maximum across supported \texttt{num} values.}
\label{fig:shape_heatmap}
\end{figure}

We measure TMEM load and store throughput at thread-block
granularity across all supported \texttt{<shape,num>}
configurations. Here, \texttt{shape = {lanes}$\times$size} determines
the memory layout in TMEM, while \texttt{num} specifies how many
such shapes are transferred by one instruction.
\Cref{fig:throughput_heatmap} shows the multiplicity sweep for
\texttt{shape=32x32b} on a single SM, together with SHFL and
shared-memory references. \Cref{fig:shape_heatmap} reports load and
store bandwidth across warp counts for each access shape, retaining
the best supported \texttt{num} at every warp count: bandwidth varies
strongly with the access shape, and \texttt{32x32b} sustains the
highest rates. With an
appropriate access configuration, TMEM achieves
up to $8\times$ the bandwidth of shared memory.

We include warp shuffle only as a reference. For bandwidth
accounting, a shuffle can be treated as one register read and one
register write. TMEM cannot directly replace shuffle,
because its lane-to-lane data exchange has much higher overhead (\texttt{shift.down} operation as shown in~\Cref{fig:onchip-latency}).
We also observe that TMEM achieves higher bandwidth with 32-bit
elements. Therefore, splitting an FP64 value into two 32-bit
elements may improve TMEM transfer performance {for FP64 data} {from a} CUDA-core perspective.

As shown in~\Cref{fig:throughput_heatmap}, for
\texttt{shape=32x32b},
\texttt{num}$=8$ already sustains about $5\times$ shared-memory
bandwidth, and \texttt{num}$\ge16$ approaches the measured peak.
This result shows that TMEM performance depends on both the access
shape and the per-instruction transfer volume.

\subsection{Programming Constraints}

TMEM provides high bandwidth, but its interface imposes several
constraints that prevent it from serving as a general-purpose
replacement for registers or shared memory.
We summarize these programming constraints as follows:

{
  \noindent \circled{1} \textbf{No efficient direct SMEM-to-TMEM path.}
  Although \texttt{tcgen05.cp} can copy data from SMEM to TMEM,
  our measurements show that this path performs poorly.
  We therefore exclude it from our design.

  \noindent \circled{2} \textbf{No efficient inter-thread data sharing.}
  {Although} \texttt{tcgen05.shift.down} can move data across the
  per-thread address spaces of TMEM, {our} measurements show
  {a 158-cycle latency}. We therefore exclude this path.

  \noindent \circled{3} \textbf{Restricted cross-warp data sharing.}
  TMEM data can be shared only by warps accessing the same allocation
  within the same SMSP. TMEM therefore cannot serve as a general
  cross-warp communication medium.

    \noindent \circled{4} \textbf{Constrained TMEM access shapes
     (\Cref{fig:shape_heatmap}).
    }
    TMEM accesses use a \texttt{shape = {lanes}$\times$size} configuration,
    {which} determines the resulting memory layout in TMEM.
    Different shapes exhibit different bandwidth characteristics.

    \noindent \circled{5} \textbf{Sufficient packing multiplicity is required.}
    The \texttt{num} parameter determines how many data slots are packed
    into one TMEM access. Our measurements show that a sufficiently
    large \texttt{num} is required to expose enough concurrency and
    sustain TMEM bandwidth.

  \noindent \circled{6} \textbf{Non-trivial access latency.}
  As~\Cref{fig:onchip-latency} shows, a TMEM access incurs a
  31-cycle latency, which must be hidden to avoid stalling computation.

  \noindent \circled{7} \textbf{Explicit asynchronous semantics.}
  TMEM accesses require explicit asynchronous issue-and-wait semantics within each thread.
  Coordinating these operations is non-trivial.
}

Note that these limitations may be specific to direct CUDA-core use
and may be less restrictive within Tensor Core pipelines. This
distinction further highlights the need for systematic performance
characterization before repurposing emerging AI hardware.

Despite these constraints, TMEM provides substantially higher
bandwidth and capacity than conventional on-chip memory tiers.

\section{\thiswork{}: Register-Centered Execution Model}
\label{sec:execution-model}

\subsection{Overview: Design Decisions}

Table~\ref{tab:tmem-recem} summarizes how RECEM translates the
observed TMEM constraints into concrete design decisions:

{
  \noindent \circledwhite{1} \textbf{Adopt a register-centric perspective.}
  Because the SMEM--TMEM path performs poorly, registers become the
  {only} practical interface {to} TMEM. Since CUDA cores
  also compute directly on register-resident data, organizing
  execution around registers follows naturally.

  \noindent \circledwhite{2} \textbf{Use TMEM as a register {back-end} memory tier.}
  From this perspective, TMEM extends register capacity by retaining
  values that are not currently active. This resembles software-managed
  register spilling, but must respect TMEM's access shapes, collective
  semantics, and explicit synchronization requirements.

  \noindent \circledwhite{3} \textbf{Decouple compute and TMEM layouts.}
  TMEM supports access shapes that do not naturally match the
  per-thread layouts used by CUDA-core computation. RECEM therefore
  explicitly packs register data before TMEM stores and unpacks it
  after TMEM loads. This decoupling allows the compute tile and the TMEM transfer tile to be sized and optimized independently.

  \noindent \circledwhite{4} \textbf{Overlap TMEM accesses with computation.}
  TMEM's non-trivial latency and asynchronous semantics require
  transfers to be overlapped with useful computation rather than
  executed sequentially.
}

The remainder of this section describes how RECEM realizes these
design principles.

\subsection{Register-Centered State Machine}
\label{sec:state-semantics}

We partition {the} application state into fixed-shape \emph{data slots}.
A slot is the smallest unit independently activated, computed, and
moved between memory tiers. Each slot $x_i$ has an execution state
$q_i$ and a physical placement $\pi_i$:
\begin{equation}\footnotesize
    q_i\in\{\mathsf{active},\mathsf{inactive}\},
    \qquad
    \pi_i\in\{\mathrm{REG},\mathrm{TMEM},
              \mathrm{SMEM},\mathrm{GMEM},{\text{etc.}}\}.
\end{equation}
The central invariant is
\begin{equation}\footnotesize
    q_i=\mathsf{active}
    \Longrightarrow
    \pi_i=\mathrm{REG}.
    \label{eq:active-reg}
\end{equation}
An active slot is available to CUDA-core computation and cannot
be moved or reclaimed. An inactive slot may remain in registers,
move to another memory tier, or be discarded when no longer live.
\begin{figure}[t]
    \centering
    \begin{tikzpicture}[
        node distance=4.5mm,
        state/.style={
            draw,
            rounded corners,
            align=center,
            minimum width=18.5mm,
            minimum height=8mm,
            inner xsep=2pt,
            inner ysep=1.5pt,
            font=\scriptsize
        },
        trans/.style={
            -{Latex[length=1.4mm]},
            semithick,
            font=\scriptsize
        }
    ]
        \node[state] (tmem)
            {$\mathsf{inactive}$\\TMEM/SMEM/GMEM};
        \node[state, right=of tmem] (ireg)
            {$\mathsf{inactive}$\\REG};
        \node[state, fill=BrandLight, right=of ireg] (areg)
            {$\mathsf{active}$\\REG};

        \draw[trans, bend left=18]
            (tmem) to node[above]{load} (ireg);
        \draw[trans, bend left=18]
            (ireg) to node[below]{store} (tmem);

        \draw[trans, bend left=18]
            (ireg) to node[above]{activate} (areg);
        \draw[trans, bend left=18]
            (areg) to node[below]{deactivate} (ireg);

        \draw[trans]
            (areg) edge[loop right, min distance=5mm]
            node{compute} (areg);
    \end{tikzpicture}
    \caption{State machine for one data slot. Computation accesses
    only active register state; TMEM movement is allowed only while
    the slot is inactive.}
    \label{fig:slot-state-machine}
\end{figure}
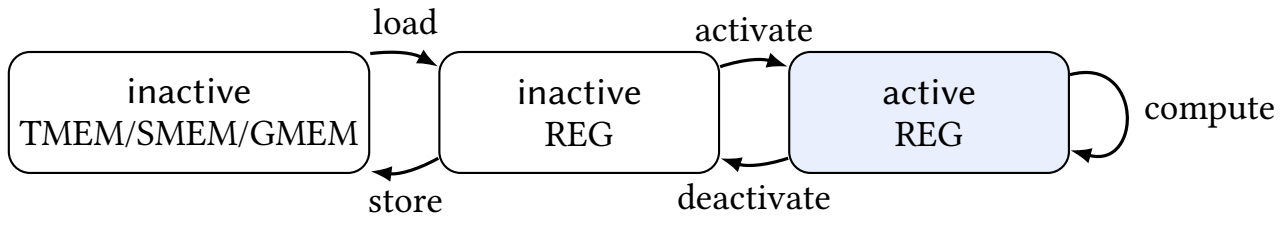
The legal transitions are
{
\footnotesize
\begin{align}
    (\mathsf{inactive},m)
    &\xleftrightarrow[\mathsf{commit}]
                       {\mathsf{fetch}}
    (\mathsf{inactive},\mathrm{REG}),
    m\in\{\mathrm{TMEM},\mathrm{SMEM},\mathrm{GMEM}\},
    \label{eq:slot-movement}
    \\
    (\mathsf{inactive},\mathrm{REG})
    &\xleftrightarrow[\mathsf{deactivate}]
                       {\mathsf{activate}}
    (\mathsf{active},\mathrm{REG}).
    \label{eq:slot-activation}
\end{align}
}
Computation is a self-transition on
$(\mathsf{active},\mathrm{REG})$. A TMEM load or store is issued
collectively by the participating warp. Its source and destination
cannot be reused until the corresponding completion condition is
satisfied.
\noindentparagraph{Register-centered movement.}
{Every transfer between two memory tiers passes through registers.
No tier exchanges data with another tier directly:}
\begin{equation}\footnotesize
    \mathrm{SMEM/GMEM}
    \leftrightarrow
    \mathrm{REG}
    \leftrightarrow
    \mathrm{TMEM}.
    {\label{eq:reg-centered-movement}}
\end{equation}
{The arrows are data paths, not a sequence. A slot is loaded into
registers from the tier that holds it, such as TMEM for retained state
and GMEM or SMEM for new input. Only then is it activated
(\Cref{eq:slot-movement,eq:slot-activation}).}
We exclude \texttt{tcgen05.cp}; our characterization shows that
its high latency makes direct SMEM-to-TMEM copies unsuitable for
fine-grained streaming. This register interface also confines
TMEM's lane--column layout to fetch and commit. CUDA-core
computation continues to use a conventional per-thread register
layout.

\subsection{Tile Flow and Phase Concurrency}
\label{sec:capacity-dataflow}

The previous subsection defines the legal transitions of one data
slot. We now aggregate slots into a logical tile and decompose each
tile into load, compute, and store phases. We first define the
tile-local dependencies and then size each phase independently.
Their overlap and combined register cost are discussed in
Section~\ref{sec:scheduling}.

\subsubsection{Tile-Local Dependency}

For a logical tile $T_k$, the load phase constructs its active
input. Each slot is either loaded from a memory tier (TMEM, SMEM, or
GMEM), or carried in registers from the previous tile. The compute
phase consumes this input. After computation, each live output is
either stored to a memory tier or carried to the next tile; a dead output
is discarded.

Thus, the tile-local flow is
\begin{equation}\footnotesize
    \underbrace{\mathsf{load}+\mathsf{carry\text{-}in}}_
               {\mathsf{L}_k}
    \rightarrow
    \underbrace{\mathsf{compute}}_{\mathsf{C}_k}
    \rightarrow
    \underbrace{\mathsf{store}+\mathsf{carry\text{-}out}}_
               {\mathsf{S}_k},
    \label{eq:tile-local-flow}
\end{equation}
with discard as the terminal path for dead output.

Within one tile, the phases follow
$\mathsf{L}_k\rightarrow\mathsf{C}_k\rightarrow\mathsf{S}_k$.
A carried slot remains in registers across tile boundaries.
A loaded slot reserves its destination registers until the load
completes, while a stored slot retains its source registers until
the store completes.

\subsubsection{Phase-Local Concurrency}

The three phases use different instruction streams and may require
different ILP to reach their throughput plateaus. We therefore
select $I_{\mathsf{L}}$, $I_{\mathsf{C}}$, and
$I_{\mathsf{S}}$ independently.

For operation class $o$ in phase
$p\in\{\mathsf{L},\mathsf{C},\mathsf{S}\}$, let
$N_o^{\mathrm{sat}}$ denote the smallest measured number of
independent operations at which its throughput plateaus. Let
$N_o(T_k,I_p)$ denote the independent operations exposed by tile
$T_k$ under phase ILP $I_p$. A valid phase configuration satisfies
\begin{equation}\footnotesize
    N_o(T_k,I_p)
    \ge
    N_o^{\mathrm{sat}},
    \qquad
    \forall o\in\mathcal{O}_p,
    \label{eq:phase-concurrency}
\end{equation}
where an operation class includes its direction and memory tier,
such as a TMEM load or an SMEM store.

TMEM loads and stores have different values of
$N_o^{\mathrm{sat}}$. However, 16 independent slot transfers
are sufficient to saturate both directions in our measurements (\Cref{fig:throughput_heatmap}).
We therefore use 16 slots as the uniform minimum TMEM
transfer width. The compute phase is sized separately according
to its own instruction mix.

We satisfy Equation~\ref{eq:phase-concurrency} within one warp.
Resident warps are introduced later for inter-phase overlap, rather
than to compensate for insufficient phase-local concurrency. The
measured saturation point gives a lower bound on tile width;
dependencies and register capacity may require a larger tile.

\subsection{Scheduling}
\label{sec:scheduling}

Phase-local ILP can saturate each phase, but does not overlap
transfer and computation. We therefore schedule phases from
different tiles. All schedules execute the same warp code; phase
roles emerge from execution progress rather than static assignment.

\subsubsection{Overlap Requirement}

After fixing phase ILP, let $T_{\mathsf{C}}$ be the measured
compute service time and $T_{\mathrm{xfer},s}$ the measured
transfer service time under schedule $s$. The latter includes both
load and store, as well as their measured contention.
The steady-state tile interval satisfies
\begin{equation}\footnotesize
    \Delta T_s
    \ge
    \max
    \left\{
        T_{\mathsf{C}},
        T_{\mathrm{xfer},s}
    \right\}.
    \label{eq:pipeline-interval}
\end{equation}
Thus, fully hiding transfer requires
\begin{equation}\footnotesize
    T_{\mathsf{C}}
    \ge
    T_{\mathrm{xfer},s}.
    \label{eq:hide-transfer}
\end{equation}
This condition determines the minimum computation per tile; the
schedule determines whether the overlap is exposed.

\subsubsection{Hardware Warp Scheduling {(SER)}}

Without software pipelining, each warp executes
$\mathsf{L}_k\rightarrow\mathsf{C}_k\rightarrow\mathsf{S}_k$.
We retain at least three resident warps per SMSP, allowing the
hardware scheduler to interleave phases from different warps.
Each warp retains only the sequential state of one tile. Register
capacity can therefore be reused across its three phases.

\subsubsection{Software-Pipelined Scheduling {(FULL)}}

Alternatively, each warp explicitly pipelines consecutive tiles:
\begin{equation}\footnotesize
    \mathsf{load}(T_{k+1})
    \parallel
    \mathsf{compute}(T_k)
    \parallel
    \mathsf{store}(T_{k-1}).
    \label{eq:software-pipeline}
\end{equation}
We retain at least two resident warps per SMSP to cover residual
stalls. This schedule exposes all three phases within one warp, but
requires buffering and completion management for three in-flight
tiles.

\subsubsection{Hybrid Software--Hardware Scheduling {(HSP)}}

With two resident warps, software pipelining need not expose all
three phases within one warp. Each warp overlaps only two phases,
while hardware scheduling supplies the remaining overlap across
warps. For example,
\begin{equation}\footnotesize
    \mathsf{load}(T_{k+1})
    \parallel
    \mathsf{store}(T_{k-1}),
    \label{eq:hybrid-pipeline}
\end{equation}
can overlap with computation in another warp. {For example,} {\Cref{fig:stream_1d_3pt}(c)} shows load/store overlapping in the 1D 3pt stencil execution pipeline.
This schedule requires less explicit buffering than full software
pipelining, while relying on fewer resident warps than hardware-only
scheduling.

\begin{txtblock}
\subsection{Register Cost}
\label{sec:register-cost}

{Overlapping phases hides transfer latency, but increases register usage.
We model per-warp register cost to check whether a schedule fits within
the register file.}

{Without intra-warp overlap, a warp runs the load, compute, and store
phases one at a time, so registers can be reused across phases. Let
$R_{\mathsf{L}}$, $R_{\mathsf{C}}$, and $R_{\mathsf{S}}$ be the
per-warp register counts of these three phases, including carried
values live in each phase. Let $R_{\mathrm{base}}$ be the persistent
control and address registers. The sequential per-warp cost is}
\begin{equation}\footnotesize
    R_{\mathrm{seq}}
    =
    R_{\mathrm{base}}
    +
    \max
    \left\{
        R_{\mathsf{L}},
        R_{\mathsf{C}},
        R_{\mathsf{S}}
    \right\}.
    \label{eq:tile-register}
\end{equation}

{With intra-warp overlap, phases from consecutive tiles run at the same
time, so their registers must stay live together. At time $\tau$, a
warp holds five live register groups besides $R_{\mathrm{base}}$:
incoming carried values, pending load destinations, active compute
values and temporaries, outgoing carried values, and pending store
sources. Each live register is counted once, and discarded slots are
excluded. The peak per-warp cost of schedule $s$ is}
\begin{equation}\footnotesize
\begin{aligned}
    R_s
    =
    \max_{\tau}
    \big[
        &R_{\mathrm{base}}
        +R_{\mathrm{carry\text{-}in},s}(\tau)
        +R_{\mathrm{load},s}(\tau) \\
        &+R_{\mathrm{active},s}(\tau)
        +R_{\mathrm{carry\text{-}out},s}(\tau)
        +R_{\mathrm{store},s}(\tau)
    \big].
\end{aligned}
\label{eq:pipeline-register}
\end{equation}

{A schedule with $W_s$ resident warps per SMSP fits only when}
\begin{equation}\footnotesize
    W_s R_s
    \le
    K_{\mathrm{REG}},
    \label{eq:schedule-register-budget}
\end{equation}
{where $K_{\mathrm{REG}}$ is the per-SMSP register budget.}

{The three schedules trade per-warp registers against warp count.
Hardware warp scheduling keeps $R_s = R_{\mathrm{seq}}$ per warp, but
needs $W_s \ge 3$ warps per SMSP. Hybrid scheduling needs $W_s \ge 2$
warps and holds up to two phases per warp at once. Full software
pipelining also needs $W_s \ge 2$ warps, but holds up to three phases
per warp at once.}

{This model explains the trade-off between register-only execution and
TMEM. In register-only execution, all inactive-but-live state stays in
registers alongside $R_{\mathrm{active},s}$. RECEM keeps
$R_{\mathrm{active},s}$ in registers and moves that inactive state to
TMEM. The only added cost is the transient load and store buffers in
\Cref{eq:pipeline-register}. TMEM helps when this trade lowers $R_s$
enough to satisfy \Cref{eq:schedule-register-budget} or support a
larger $W_s$.}
\end{txtblock}

\subsection{Programming Interface}
\label{sec:programming-interface}

We expose the execution model through six primitives that separate
register-layout conversion from asynchronous transfer.
The \texttt{pack} primitive converts selected live values from the
compute-oriented register layout into packed transfer slots, while
\texttt{unpack} reconstructs the active register layout.
The selected values may include retained and inter-tile carried
state assigned to a memory tier. Transfer {instructions use} a
power-of-two {width, so each transfer is greedily decomposed into
aligned power-of-two chunks (\Cref{sec:implementation})}. This packing policy has
not imposed a practical constraint in our evaluation.

\texttt{load\_commit} and \texttt{store\_commit} submit one packed
transfer and return a completion token. Their corresponding
\texttt{sync} operations wait for completion. %
Listing~\ref{lst:programming-interface} shows the tiled
execution.

The listing specifies dependencies within one tile rather than a
fixed global schedule. Calls from different tiles may be
interleaved by hardware, software-pipelined, or hybrid scheduling.
Only \texttt{load\_sync} must precede the corresponding
\texttt{unpack}, while \texttt{store\_sync} must complete before
its packed source registers are reused.

\begin{figure}[t]
\begin{minipage}[c]{0.45\textwidth}
\begin{lstlisting}[
caption={Canonical tiled execution using the programming interface.},
label={lst:programming-interface}
]
for (Tile T_k : tile(domain, tile_shape)) {
  // Load retained state into registers
  Packed packed_in;
  ld = load_commit(T_k, memory_tier, packed_in);
  load_sync(ld);
  active_window = 
       unpack(T_k, packed_in, input(T_k));
  // Compute the transient output
  Tile result = compute(T_k, active_window);
  // Store the retained state
  Packed packed_out = pack(T_k, active_window);
  st = store_commit(T_k, memory_tier, packed_out);
  store_sync(st);
}
\end{lstlisting}
\end{minipage}
\end{figure}

\begin{txtblock}
\subsection{Implementation}
\label{sec:implementation}

The primitives are C++ templates resolved at compile time. {They do not
use} shared-memory staging or register shuffles.

\subsubsection{{Packing and Unpacking}}
\texttt{pack} and \texttt{unpack} are fully unrolled index maps
between the compute layout and a register array of 32-bit transfer
words. Tile shape, data type, and the selection of retained values are
template parameters{, so the index map} compiles to register renaming. FP64 values
are split into two 32-bit words, the width at which TMEM transfers
perform best (\Cref{sec:tmem_characterization}). {While our
implementation writes these compile-time maps directly, expressing them
with generic layout abstractions such as CuTe~\cite{cute} is a possible
extension.}

\subsubsection{{Transfer and Synchronization}}
\texttt{store\_commit} and \texttt{load\_commit} decompose an
$N$-word transfer into \texttt{tcgen05.\{st,ld\}.32x32b.xW}
instructions at compile time. At each {step}, a recursive
template picks the {largest aligned} power-of-two {width} $W$ that {fits} the remaining words, up to a tuned {maximum} of 8, 16, or 32
(\Cref{fig:throughput_heatmap}). For example, a {32-word transfer} becomes
a single \texttt{.x32} instruction. {The \texttt{load\_sync} and
\texttt{store\_sync} primitives emit \texttt{tcgen05.wait::ld} and
\texttt{tcgen05.wait::st}, respectively.}

\subsubsection{{Backend Selection}}
{We also pass the} memory tier {as} a template parameter. REG, SMEM, and TMEM
differ only in the bodies of {\texttt{load\_commit}{,}
\texttt{store\_commit}}{, and their \texttt{sync} primitives,} {selected with \texttt{if constexpr}}~{(Appendix~\ref{app:template})}. {We
use a static check to ensure no} \texttt{tcgen05} transfer {appears}
elsewhere in the kernel.

\subsubsection{{Programmability and Autotuning}}
{Applying} \thiswork{} to a new workload {requires specifying only}
{the retained-state index map}{,} {without changing the numerical algorithm.
We then use exhaustive autotuning to select the tile shape, backend,
transfer width, schedule, and workload-specific parameters such as
temporal depth for stencils} (\Cref{sec:eval:setup}). {While
compile-time templates and autotuning provide semi-automation, fully
automatic code generation in a DSL or compiler remains future work.}
\end{txtblock}

\section{Temporal Blocking for Stencils {Using RECEM}}
\label{sec:stencil-temporal-blocking}

\subsection{Background}

A stencil is a compute pattern that applies the same local function at every
point of a regular grid. For a field $u$ on a $d$-dimensional lattice and a
fixed offset set $\mathcal{S}$, one step is
\begin{equation}\footnotesize
  u^{(t+1)}(\mathbf{x}) =
  F\!\left(\left\{u^{(t)}(\mathbf{x}+\boldsymbol{\delta})
  \mid \boldsymbol{\delta}\in\mathcal{S}\right\}\right).
\end{equation}
A linear stencil specializes $F$ to a weighted sum. We name each
multidimensional stencil by dimension, neighborhood shape, and radius, with
\begin{equation}\footnotesize
  \begin{aligned}
    \mathcal{S}_{\mathrm{star}}(r)
      &=\{\mathbf{0}\}\cup
        \{\pm k\mathbf{e}_j:1\le k\le r,1\le j\le d\},\\
    \mathcal{S}_{\mathrm{box}}(r)
      &=\{\boldsymbol{\delta}\in\mathbb{Z}^d:
        \|\boldsymbol{\delta}\|_\infty\le r\}.
  \end{aligned}
\end{equation}
In 1D these shapes coincide, so we call the radius-one case simply
1D 3pt; elsewhere we use names such as 2D box r1 and 3D star r4.

This compute pattern is widely used in scientific \textcolor{black}{and engineering}
applications~\cite{hagedorn2018high}. Although low-order 2D stencils are widely used as optimization
benchmarks~\cite{convstencil,spider,lorastencil}, many production PDE solvers use 3D high-order
discretizations \textcolor{black}{(since most of the modeling in science and engineering is for the spatial three dimensions)}. High-order finite-difference stencils are common in
seismic wave propagation, weather forecasting, and computational
fluid dynamics~\cite{8425394,10.1109/SC41406.2024.00025}.
For example, production seismic imaging uses a 3D star r4 stencil
with eighth-order spatial accuracy on large domains~\cite{9307876}.

Stencil kernels usually have low arithmetic intensity and are
bounded by device-memory bandwidth~\cite{10.1145/2751205.2751240}.
Spatial blocking improves on-chip reuse within one time step, but
does not remove traffic between time steps~\cite{zhaobricks}.
Temporal blocking combines {$T$} steps and retains intermediate
values on chip~\cite{Matsumura2020AN5D,rawat2016effective,
Holewinski:2012:HCG:2304576.2304619,Meng:2009:PMA:1542275.1542313,
10.1145/2830018.2830025}. {However, temporal blocking is {most} effective {on}}
low-order {stencils}~\cite{Matsumura2020AN5D,ebisu}{. {For high-order 3D stencils, limited} on-chip capacity {often} prevents it from shifting the bottleneck from {device} memory to computation}~\cite{ebisu}.

These limits become stronger for high-order stencils. With radius
$r$, temporal depth {$T$} and dimension $d$, the dependency span grows with {$(rT)^d$},
increasing the amount of intermediate data{, so} a kernel can
reach on-chip resource limits before device-memory
traffic is {amortized}.

{While temporal blocking for high-order 3D stencils is} {challenging}{, it {matches} RECEM {in two ways}. First,} {TMEM}
{supplies additional on-chip capacity, which} {relaxes} {the resource limit
of temporal blocking. Second, temporal blocking keeps data on chip for
future time steps. This data is the inactive-but-live state that {RECEM} retires to a {back-end memory} tier.}

\begin{figure}[t]
\begin{minipage}[c]{0.45\textwidth}
\begin{lstlisting}[
language=C++,
caption={Mapping N.5D streaming to RECEM.},
label={lst:n5d-recem}]
for (StreamTile k : stream_tiles) {
  Tile carry_in = load_new_stream(k);
  for (int s = 0; s < DEPTH; ++s) {
    Tile T_ks = make_tile(k, s);
    // Load phase
    ld = load_commit(T_ks, memory_tier[s], packed_in);
    load_sync(ld);
    active_window = 
        unpack(T_ks, packed_in, carry_in);
    // Compute phase
    active_window =
        stencil_computation(active_window);
    // Store phase
    packed_out = pack(active_window, T_ks);
    carry_out = extract_carry(active_window, T_ks);
    st = store_commit(
        packed_out, memory_tier[s], T_ks);
    store_sync(st);
    carry_in = carry_out;
  }
  store_output(carry_in);
}
\end{lstlisting}
\end{minipage}
\end{figure}

\begin{figure*}[t]
\centering
\includegraphics[width=\textwidth]
{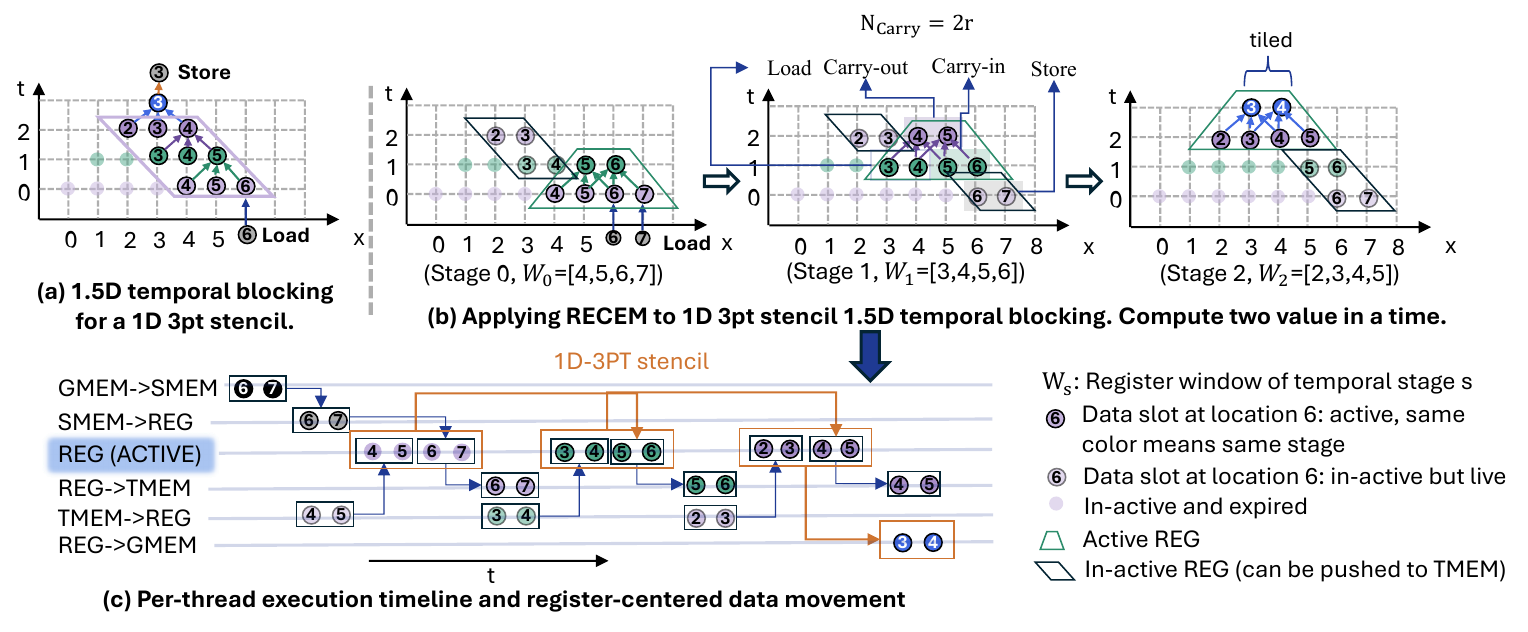}
\caption{TMEM-backed register-centered 1.5D temporal
blocking. (a) A 1D 3pt stencil blocked as a parallelogram
tile. (b) Each temporal stage advances a register window: active
values compute, inactive-but-live values form the carry state.
(c) Carry state is retired to and reactivated from TMEM. The 1D
case is illustrative; we target 2D and 3D stencils.}
\label{fig:stream_1d_3pt}
\end{figure*}

\subsection{Mapping N.5D Streaming to RECEM}
\label{sec:n5d-recem}

The main difficulty of temporal blocking is managing dependencies
between time steps. N.5D temporal blocking selects one spatial
dimension as the streaming dimension and tiles the remaining
dimensions~\cite{Matsumura2020AN5D,ebisu}. Rather than advancing
the complete spatial domain between time steps, it advances the
stream coordinate and temporal stage together, forming the
space--time parallelogram in
\Cref{fig:stream_1d_3pt}(a).

Consider a 1D stencil of radius $r$. To produce a stream tile of
$S$ outputs, one temporal stage requires $S+2r$ inputs. The $S$
new values are produced by the preceding temporal stage, while the
remaining $2r$ values are retained from the preceding stream tile.
After processing the tile, another $2r$ values remain live and are
carried to the next stream tile. N.5D therefore does not remove the
stream-direction dependency; it reduces it to a fixed-size boundary
state at each temporal stage.

For higher-dimensional stencils, each scalar in this stream becomes
a cross section perpendicular to the streaming dimension. Let
$A_\perp$ denote its size:

Here, \(A_\perp=1\), \(X\), and \(XY\) for 1D, 2D streamed
along \(y\), and 3D streamed along \(z\), respectively.
For each temporal stage,
\begin{equation}\footnotesize
\left(
N_{\mathrm{input}},
N_{\mathrm{output}},
N_{\mathrm{carry}}
\right)^{\mathrm{stage}}
=
A_\perp\left(S+2r,\;S,\;2r\right).
\label{eq:n5d-carry}
\end{equation}
A temporal block of depth {$T$} therefore retains
{$2rTA_\perp$} values between adjacent stream tiles.

This dataflow directly matches \textcolor{black}{that of} RECEM. During a \textcolor{black}{time step}, the current
window is active and remains in registers. After the window
advances, the boundary values become inactive-but-live: they are
not used by the current tile, \textcolor{black}{yet} are required by the next stream
tile. RECEM retires this carry state to TMEM and directly reuses
\textcolor{black}{the} expired register slots. Before processing the next stream tile, the
carry is reactivated from TMEM and concatenated with the new
stream values.

\Cref{lst:n5d-recem} summarizes this tile-local dataflow. The
listing specifies the dependency order rather than the final
schedule, \textcolor{black}{while} \Cref{sec:scheduling} \textcolor{black}{discusses the schedule that} overlaps transfers and computation
from different stream tiles.

\textcolor{black}{The} \texttt{pack} and \texttt{unpack} {primitives} map the logical carry state to
TMEM's layout, {keeping the main computation agnostic to {TMEM's layout}}. The corresponding commit and wait
operations follow the RECEM transition rules. Dependencies in the
non-streaming dimensions are handled separately through warp
shuffle, and shared memory additionally when multiple warps {are} involved.

\section{Implementation and Evaluation}
\label{sec:eval}

This section answers three questions. First, is our implementation
competitive with state-of-the-art stencil systems? Second, what
does TMEM provide beyond registers and shared memory? Finally,
does this additional memory tier push the temporal-blocking frontier
for high-order 3D stencils?

\subsection{Methodology and Experimental Setup}
\label{sec:eval:setup}

\subsubsection{Implementations}
We implement the same N.5D temporal-blocking algorithm with {three}
RECEM backends. RECEM-REG keeps both active and inactive-but-live
states in registers. RECEM-TMEM stores this state in TMEM while
keeping the active working set in registers. Similarly, RECEM-SMEM stores the state in shared memory{. We {evaluate} RECEM-SMEM in the controlled studies of \Cref{sec:eval:tmem} {and the comparison in \Cref{sec:eval:smem-model}}}.
\textcolor{black}{With all RECEM backends,} the stencil arithmetic,
domain decomposition, and inter-warp communication are otherwise
unchanged{. The backend is one template parameter that selects the
bodies of the transfer {and synchronization} primitives (\Cref{sec:implementation})}.

\subsubsection{Platforms}
We evaluate mainly on one NVIDIA GB200 GPU and use one NVIDIA B300 GPU
for supplementary evaluation.
Their per-GPU theoretical ceilings are, respectively, 80 and 83.3~TFLOP/s
for FP32, 40 and 1.39~TFLOP/s for native FP64, and 8~TB/s of HBM
bandwidth~\cite{nvidiaGB200NVL72,nvidiaGB300NVL72}.
Thus, B300 provides similar FP32 throughput but substantially lower native
FP64 throughput, for which we use GB200 in the main frontier study.
{GB200 has 152 SMs at up to 2062~MHz and B300 has 148 SMs at up to
2032~MHz. All RECEM results are measured with CUDA~13.1.}

\begin{figure*}[t]
\centering
\includegraphics[width=\textwidth]{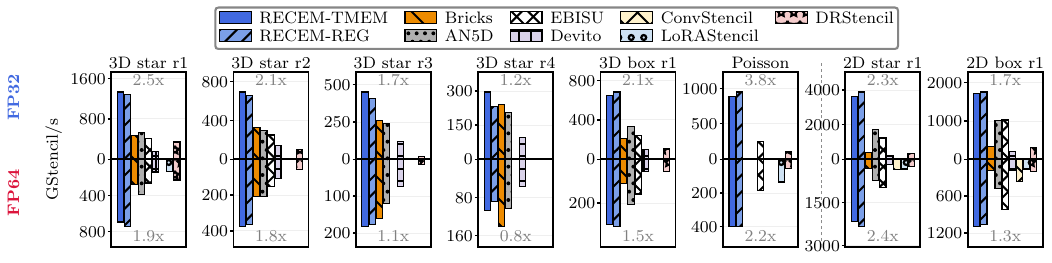}
\caption{Overall GB200 performance. RECEM and exact-domain baselines use
$512^3$ 3D and $16384^2$ 2D cells; EBISU 3D uses qualified volume-matched
winner shapes (baseline-favorable). Panels show absolute GStencil/s, FP32 up
and FP64 down, independently scaled. Gray: faster-RECEM speedup over the
strongest eligible baseline; missing bars: unsupported.}
\label{fig:overall}
\end{figure*}

\subsubsection{Benchmarks}
We evaluate 3D star stencils with radii $r=1$--$4$, a radius-one
3D box stencil, Poisson, a radius-one 2D star stencil, and a
radius-one 2D box stencil.

The high-order 3D star stencils are our primary targets. After
temporal blocking, they are neither device-memory-bound nor
compute-bound; their performance is constrained by the register
capacity required for active and inactive-but-live states. Increasing
the radius enlarges both components and makes these stencils suitable
for evaluating whether TMEM extends the register-feasible parameter
space.

{All benchmarks are linear Jacobi updates, as in the systems we
compare against. They abstract the local computation of production
codes, which are often nonlinear or have variable coefficients. RECEM
does not rely on linearity. \Cref{sec:related} discusses FFT-based methods
for the linear case.}

The remaining stencils provide performance references across
dimensions and neighborhood shapes. Some already approach their
compute bound after temporal blocking and therefore offer less
opportunity for additional on-chip memory capacity to improve performance. We
include them to evaluate RECEM's overhead and generality.

\subsubsection{Baselines}
We compare against {state-of-the-art} \textcolor{black}{stencil libraries and implementations in}
three classes: production-oriented stencil
frameworks, Bricks~\cite{zhaobricks} and Devito~\cite{devito}; temporal-blocking
systems, AN5D~\cite{Matsumura2020AN5D}, EBISU~\cite{ebisu}, and
DRStencil~\cite{drstencil}; and Tensor-Core-based systems,
LoRAStencil~\cite{lorastencil}, ConvStencil~\cite{convstencil}, and
SPIDER~\cite{spider}. We include only the correctness-qualified workload and
precision combinations supported by each artifact.

SPIDER is a special case: its pinned artifact provides only a 2:4 sparse
Tensor-Core FP16 implementation of a 2D box-r7 stencil, with no FP32, FP64,
TF32, or 3D implementation. We therefore exclude it from the primary
FP32/FP64 comparison.

\begin{table}[t]
\centering
\caption{{Temporal depth $T$ of the configurations in
\Cref{fig:overall} on GB200. Bricks, Devito, and LoRAStencil use $T=1$,
DRStencil uses $T=2$, and ConvStencil uses $T=3$. --: unsupported.}}
\label{tab:overall-temporal-depth}
\begin{txtblock}
\footnotesize
\setlength{\tabcolsep}{2.8pt}
\begin{tabular}{lcccc@{\hspace{6pt}}cccc}
\toprule
 & \multicolumn{4}{c}{FP32} & \multicolumn{4}{c}{FP64} \\
\cmidrule(lr){2-5}\cmidrule(lr){6-9}
 & & & \multicolumn{2}{c}{RECEM} & & & \multicolumn{2}{c}{RECEM} \\
\cmidrule(lr){4-5}\cmidrule(lr){8-9}
Workload & AN5D & EBISU & REG & TMEM & AN5D & EBISU & REG & TMEM \\
\midrule
3D star r1 & 5  & 8  & 6 & 6 & 4  & 8  & 4  & 4  \\
3D star r2 & 4  & 5  & 2 & 3 & 2  & 4  & 2  & 2  \\
3D star r3 & 1  & -- & 2 & 2 & 1  & -- & 2  & 2  \\
3D star r4 & 1  & -- & 2 & 2 & 1  & -- & 2  & 2  \\
3D box r1  & 3  & 4  & 2 & 2 & 4  & 5  & 2  & 2  \\
Poisson    & -- & 4  & 2 & 2 & -- & 6  & 2  & 2  \\
2D star r1 & 16 & 10 & 8 & 8 & 16 & 10 & 10 & 10 \\
2D box r1  & 8  & 6  & 3 & 6 & 10 & 5  & 5  & 8  \\
\bottomrule
\end{tabular}
\end{txtblock}
\end{table}

\subsubsection{Parameter Setting}
We tune {the per-thread tile {size along non-streaming dimensions}, stream-tile
length $S$,} temporal depth $T$, the number of cooperating warps,
{back-end memory tier}, and schedule. {The search discards any configuration whose build spills.
FP64 configurations are searched on GB200. FP32 configurations are
searched on B300 and re-measured on GB200 without a
second search.} Several warps are grouped when values must be exchanged
along the $y$ axis. We also tune each baseline within the parameter
space supported by its artifact. Our analysis primarily focuses on
temporal-blocking depth. {\Cref{tab:overall-temporal-depth} lists the
depth of each temporal-blocking configuration in \Cref{fig:overall}.}

{For scheduling, we evaluate} hardware-managed scheduling (SER), explicit software
pipelining (FULL), and their hybrid (HSP). SER is fastest in nearly all
evaluated configurations; in the few cases where another schedule is
nominally faster, the difference remains within measurement variability.
RECEM therefore generally relies on hardware warp scheduling.

\begin{txtblock}
\noindentparagraph{Best-configuration comparisons versus controlled
studies.} The cross-system comparisons
(\Cref{fig:overall}) show each system and each RECEM
backend at its own best configuration, so RECEM-REG and RECEM-TMEM may
differ in depth, tile shape, and occupancy. The controlled studies
(\Cref{tab:tmem-resource-tradeoff} {and \Cref{fig:depth-schedule}}) instead vary
temporal depth with all else fixed. They isolate how depth changes
register pressure and throughput under each backend. The two answer
different questions and need not rank the backends identically.
\end{txtblock}

We use problem sizes of $16{,}384^2$ cells for 2D
stencils and $512^3$ cells for 3D stencils: enough to saturate the device. RECEM and exact-domain
baselines use these shapes directly. EBISU's cooperative 3D kernels
instead use correctness-qualified, volume-matched winner shapes with
at least $512^3$ cells to avoid incomplete execution waves.
ConvStencil uses a $16{,}390^2$ physical 2D domain but credits only its
$16{,}384^2$ valid extent. Padding and halo cells are never counted.
Giving RECEM the same winner-specific domain treatment as EBISU would
raise our results{: with {EBISU-style} exact-fill domains, which
contain only whole tiles and full waves~{(Appendix~\ref{app:exact-fill})}, the geometric-mean speedups
rise to $2.24\times$ in FP32 and $1.72\times$ in FP64}. We conservatively
keep RECEM on the common {$16{,}384^2$ and $512^3$ domains} in~\Cref{fig:overall}.

\subsubsection{Metrics and Timing}
We warm up the GPU before timing, repeatedly measure kernel execution
using CUDA events, and report the median effective GStencil/s over
logical-domain updates. Padding, dependency halos, and redundant
computation receive no credit. Every reported configuration passes
exact-configuration correctness checks against an independent
reference at the same logical depth.
{No reported RECEM build spills registers, except the rows explicitly
marked as spilling. We check the \texttt{ptxas} report of every build
for zero spill and zero stack frame.}

\subsection{RQ1: Overall Performance}
\label{sec:eval:performance}

\subsubsection{{Best RECEM Performance on GB200}}
\Cref{fig:overall} compares the strongest configuration of each system across
the benchmark suite. For RECEM, we select the faster of the REG and TMEM
backends independently for each workload and precision. Best RECEM outperforms
the strongest eligible baseline in {15} of the 16 comparisons, with geometric-mean
speedups of {$2.08\times$} in FP32 and {$1.53\times$} in FP64, and maximum speedups
of {$3.79\times$} and {$2.36\times$}, respectively. The only exception is FP64 3D
star r4, where Bricks remains faster; we analyze this boundary in
\Cref{sec:eval:frontier}.

\subsubsection{{TMEM versus REG on 3D Star Stencils}}
TMEM outperforms REG for {all four} 3D star-shaped radii {in FP32 and for
r2--r4 in FP64}
on the common $512^3$ domain.
For FP32, TMEM improves {r1 to r4 by $4.3\%$, $5.6\%$, $10.7\%$, and $28.5\%$.
For FP64, it improves r2 to r4 by $2.9\%$, $2.8\%$, and $21.0\%$, and REG is $7.3\%$
faster at r1.}
These results show that TMEM is most beneficial when the retained state creates
substantial register pressure, {while} its transfer overhead can dominate when
the state still fits comfortably in registers.
{At r1, TMEM still wins} {because each backend
appears at its own best configuration. Both FP32 3D star r1
winners use $T=6$ and run one 12-warp CTA per SM. TMEM {uses a
stream tile of $S=3$ along $z$ instead of $S=2$ and still} needs only 127
registers per thread, while REG needs 165.}

\subsection{RQ2: What Does TMEM Enable?}
\label{sec:eval:tmem}

\begin{figure}[t]
\centering
\includegraphics[width=\columnwidth]{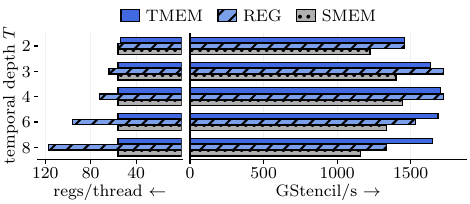}
\caption{FP32 2D box r1 temporal-depth scaling on B300 at a fixed
tile shape{, {with} each configuration at its own exact-fill domain}. The right and left regions report
GStencil/s and registers per thread on independent scales. TMEM caps
register use while REG grows with depth and loses throughput.}
\label{fig:depth-schedule}
\end{figure}

\begin{txtblock}
TMEM gives retained state its own capacity{, so} register use
{stays} nearly flat as temporal depth grows {and TMEM maintains
higher concurrency} than REG and SMEM {at $T=4$ in
\Cref{tab:tmem-resource-tradeoff} and $T=8$ in \Cref{fig:depth-schedule}}
(\Cref{sec:eval:depth}). Since
every configuration in this section uses four-warp CTAs, {higher
concurrency corresponds to more} resident CTAs/SM{, or} higher occupancy.
TMEM also avoids the code-generation overhead that a register limit
causes even without spilling (\Cref{sec:eval:no-spill}).

{However, TMEM introduces} two costs. {First, its} transfer
latency cannot be amortized when the retained state fits in registers,
so REG remains faster on {most} low-order stencils {of
\Cref{fig:overall}}. {Second, its} capacity
is bounded, so TMEM keeps only one resident CTA/SM once a CTA allocates
256 of the 512 columns.
\end{txtblock}

\begin{table}[t]
\centering
\caption{Resource trade-offs of the FP32 3D star r1 stencil on
B300{, {with} each configuration at its own exact-fill domain}.
{Each row is} the best spill-free configuration for {its depth
and} backend. {A row marked \emph{spilled} is the best configuration
that spills.} Memory footprints are per CTA{, and each} CTA contains
four warps. {We omit $T=6$ and $T=7$, which follow the pattern of
$T=5$ and $T=8$.}}
\label{tab:tmem-resource-tradeoff}
\small
\setlength{\tabcolsep}{3.5pt}%
\begin{tabular}{clrrrrr}
\toprule
$T$ & Backend & Regs/ & SMEM & TMEM & CTAs/ & GStencil/s \\
    &         & thread & (KiB) & (KiB) & SM & \\
\midrule
\multirow{3}{*}{2}
 & TMEM & {150} & 56  & 32  & 3 & \textbf{{1188.6}} \\
 & REG  & 145 & 56  & --  & 3 & {1171.9} \\
 & SMEM & {190} & 88  & --  & 2 & {996.2} \\
\midrule
\multirow{3}{*}{3}
 & TMEM & 168 & 56  & 64  & 3 & \textbf{{1475.4}} \\
 & REG  & 168 & 56  & --  & 3 & {1310.8} \\
 & SMEM & 128 & 104 & --  & 2 & {1005.1} \\
\midrule
\multirow{4}{*}{4}
 & TMEM & 168 & 60  & 64  & 3 & \textbf{{1534.3}} \\
 & REG  & 231 & 60  & --  & 2 & {1379.8} \\
 & REG {(spilled)} & {255} & 60 & -- & {2} & {1172.0} \\
 & SMEM & {108} & {102} & --  & {2} & {805.3} \\
\midrule
\multirow{3}{*}{{5}}
 & {TMEM} & {179} & {64} & {128} & {1} & \textbf{{1225.8}} \\
 & {REG} & {253} & {64} & {--} & {2} & {1201.6} \\
 & {SMEM} & {141} & {144} & {--} & {1} & {648.7} \\
\midrule
\multirow{3}{*}{{8}}
 & {TMEM} & {177} & {76} & {128} & {1} & \textbf{{860.1}} \\
 & {REG (spilled)} & {255} & {76} & {--} & {2} & {326.0} \\
 & {SMEM} & {118} & {174} & {--} & {1} & {421.0} \\
\bottomrule
\end{tabular}
\end{table}

\subsubsection{{Enabling Deeper Temporal Blocking and Higher} {Concurrency}}
\label{sec:eval:depth}
\Cref{tab:tmem-resource-tradeoff} shows how temporal depth shifts
retained-state pressure onto the selected memory tier. At $T=2$, {REG
and TMEM are within $1.5\%$ of each other} because {the} retained state
still fits in registers.
By $T=4$, REG grows from 145 to 231 registers per thread and drops
from three to two resident CTAs/SM. SMEM instead grows from 88 to
{102}~KiB/CTA and {stays at two CTAs/SM}. TMEM uses 168
registers and retains three CTAs/SM, reaching {1534.3}~GStencil/s{,
the highest throughput of any backend at any depth}{. This is}
{1.11}$\times$ {as fast as} REG and {1.91}$\times$ {as fast as} SMEM. {The best spilling REG
configuration at this depth reaches only 1172.0~GStencil/s.}

\Cref{fig:depth-schedule} shows the same effect for the FP32 2D
box r1 stencil. From $T=2$ to $T=8$, REG grows from 56 to {117}
registers per thread. In the underlying sweep, SMEM grows from
approximately 20 to {44}~KiB/CTA and falls from eight to four resident
CTAs/SM{. Both} backends lose throughput at deeper blocking depths.
{REG remains marginally faster at its best depth, $T=4$.}
TMEM remains at {56} registers from {$T=3$} onward, retains at least
seven CTAs/SM, and sustains {1632--1701}~GStencil/s. Together, these
results show that TMEM provides additional dedicated capacity for
retained state, reducing the register and shared-memory pressure that
otherwise lowers concurrency as depth grows. Within our evaluated
range, this preserves higher {concurrency} at deeper temporal-blocking
depths and broadens the feasible optimization space.

\begin{txtblock}
\Cref{tab:tmem-resource-tradeoff} also shows where TMEM stops helping. From $T=5$, the
retained state exceeds 128 TMEM columns, so the power-of-two allocation
grows to 256 of the 512 columns (128~KiB) per CTA. {Because {the system}
reserves one 32-column unit per SM, only 480 columns are available.
A second 256-column CTA therefore does not fit}, so
TMEM keeps only one resident CTA/SM{. Throughput then drops} with depth for every backend.
{While} TMEM still leads at each depth and REG spills from $T=6${,}
the optimum {remains at} $T=4$.
\end{txtblock}

\subsubsection{{Lowering Code-Generation Overhead}}
\label{sec:eval:no-spill}
\begin{txtblock}
At $T=3$ in \Cref{tab:tmem-resource-tradeoff}, REG and TMEM report the same 168 registers per thread, the
same SMEM footprint, and the same three CTAs/SM. However, TMEM is
$12.6\%$ faster. Without a constraint, this REG configuration allocates
192 registers per thread. It reaches 168 registers, and thus three
CTAs/SM, only through a launch-bounds limit. Neither version spills,
but the limit changes the generated code. \Cref{tab:sass-count} counts
the static SASS instructions in the main $z$-loop body under
CUDA~13.1. Constraining REG to 168 registers adds 105 {static} instructions, an
increase of $8\%$. {Integer address arithmetic and branches grow by 124
instructions, partially offset by 19 fewer instructions in other
categories}, while the FFMA/FMUL and memory/shuffle counts stay
unchanged. TMEM-168 contains 71 fewer instructions than REG-168,
despite 27 TMEM-related instructions. Moving the retained state out of
registers removes the pressure that forced this {extra address and
branch overhead}.
\end{txtblock}

\begin{table}[t]
\centering
\caption{{Static SASS instruction counts in the main $z$-loop body of
the FP32 3D star r1, $T=3$ configuration of
\Cref{tab:tmem-resource-tradeoff} (CUDA~13.1).}}
\label{tab:sass-count}
\small
\setlength{\tabcolsep}{2.5pt}%
\begin{txtblock}
\begin{tabular}{lrrr}
\toprule
Instructions & REG-192 & REG-168 & TMEM-168 \\
 & & (launch bounds) & \\
\midrule
FFMA/FMUL               & 672 & 672 & 672 \\
Memory/shuffle          & 174 & 174 & 174 \\
Integer/address+branch  & 322 & {446} & 319 \\
TMEM-related            & 0   & 0   & 27 \\
Other                   & 141 & 122 & 151 \\
\midrule
Total                   & 1309 & {1414} & 1343 \\
\bottomrule
\end{tabular}
\end{txtblock}
\end{table}

\subsection{RQ3: Pushing the Temporal-Blocking Frontier}
\label{sec:eval:frontier}

On GB200, we study the challenging radius-four 3D star using
EBISU-style {exact-fill} domains~{(Appendix~\ref{app:exact-fill})}.

\begin{figure}[t]
\centering
\includegraphics[width=\columnwidth]{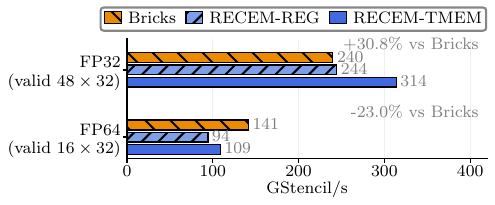}
\caption{GB200 radius-four 3D star frontier with EBISU-style
{exact-fill} domains. Gray: TMEM versus Bricks.}
\label{fig:frontier}
\end{figure}

\Cref{fig:frontier} shows that in FP32, spill-free TMEM reaches
{313.8}~GStencil/s, {28.4\%} above {REG} and {30.8\%} above Bricks; in
FP64, it leads REG by {15.3\%} but trails Bricks by {23.0\%}. Bricks uses
{$T=1$} and computes each credited stencil update once. RECEM instead
uses $T=2$ and computes an overlapped tile while crediting only its
valid region. Its cross-sectional executed-to-credited work ratio is
  $\rho_{\mathrm{work}}=
  \frac{X_{\mathrm{tile}}Y_{\mathrm{tile}}}
       {X_{\mathrm{valid}}Y_{\mathrm{valid}}}${.}
In FP64, the $32\times48$ tile produces only a $16\times32$ valid
region, so $\rho_{\mathrm{work}}=3.0$. Compared with depth-one Bricks,
RECEM therefore performs three stencil evaluations per credited update;
two are redundant{, accounting for} two thirds of the computation. For this
compute-heavy 3D star r4 stencil, the redundant FP64 arithmetic outweighs
the traffic saved by temporal {blocking}, causing RECEM-TMEM to trail Bricks.

Reducing this overhead requires a larger tile so that the valid region
occupies a larger fraction of the computation window. TMEM cannot provide
that expansion: RECEM uses it to retain inactive-but-live state between
stages, while the active computation window remains in registers. A wider
tile enlarges this active window and its register, thread, and shared-memory
requirements, which TMEM capacity does not remove. Nevertheless,
FP32 admits a $64\times48$ tile with a $48\times32$ valid region, and TMEM
pushes this radius-four frontier to {313.8}~GStencil/s, outperforming REG
and Bricks.

\subsection{Discussion: RECEM Beyond TMEM Capacity}
\label{sec:eval:smem-model}

Our primary study targets temporal blocking limited by register pressure, where
TMEM provides additional capacity for retained state. This focus leaves an
evidence gap outside that regime. We therefore perform a bounded own-optimum
search of RECEM-SMEM on the low-order 3D star r1 and 2D box r1 in FP32 and
FP64, with each system evaluated at its own best configuration. RECEM-SMEM
outperforms the strongest qualified {state-of-the-art} baseline in three of the four cells by
$1.37$--$2.00\times$; the remaining FP64 2D-box cell is only 3.7\% below
EBISU~\cite{ebisu}. EBISU and PERKS are designed around shared
memory~\cite{ebisu,zhangperks}, {while} RECEM-SMEM uses the same memory tier
{and preserves} RECEM: active computation remains in registers. Thus, within
this limited set, the result suggests that RECEM itself contributes part of the
performance gain. This benefit lets RECEM remain competitive with,
and often outperform, {state-of-the-art baselines} beyond the register-pressure scenarios that
motivate our primary study.

\begin{txtblock}
\section{Applicability and Limitations}
\label{sec:eval:limits}

\noindentparagraph{{When TMEM helps.}}
TMEM complements registers and shared memory rather than replacing
them. It wins when retained state forces a register-only kernel to
{reduce} depth, {concurrency}, or {code-generation efficiency}. It loses when the state fits
in registers and the transfer latency cannot be amortized. For a new
kernel, the register-cost model of \Cref{sec:register-cost} and the
overlap condition of \Cref{eq:hide-transfer} {can help identify} which case applies.

\noindentparagraph{{TMEM capacity limit.}}
TMEM is also a bounded tier. {Because} one 32-column unit is
{reserved} by the system, {TMEM keeps only one resident CTA/SM}
once {a} CTA allocates {256 of the 512 columns}{.}
\Cref{tab:tmem-resource-tradeoff} shows {this drop} from
$T=5$.

\noindentparagraph{{Asynchronous correctness.}}
Since transfers are asynchronous, the main correctness risk is
a {data race}, such as a {load} that reads a slot before its store
completes. RECEM confines all TMEM traffic to {\texttt{load\_commit}
and \texttt{store\_commit}, and} {enforces} {\texttt{store\_sync} before
any later \texttt{load\_commit} of the same slot}. A static check rejects
any other \texttt{tcgen05} call site, and we check every reported
configuration against an FP64 reference.

\noindentparagraph{{Hardware availability.}}
Adopting RECEM requires
hardware with TMEM, which today means NVIDIA's datacenter Blackwell
GPUs and the announced Rubin generation.
\end{txtblock}

\section{Related Work}
\label{sec:related}

General stencil optimizations have been discussed in the
background and main text. Here, we focus instead on recent work that exploits or repurposes emerging hardware features for stencil and related workloads.

\noindentparagraph{Tensor Cores.}
Tensor Cores have been retargeted well beyond GEMM. Stencils in particular
have seen a sustained line of work mapping the computation onto the MMA
datapath: TCStencil~\cite{tcstencil} first expressed stencil updates as
weighted reductions on the MMA unit, followed by {later}
formulations~\cite{convstencil,lorastencil,flashfftstencil,sparstencil}. The same strategy has been applied to scan and
reduction~\cite{dakkak2019}, FFT~\cite{tcfft}, sparse matrix
multiplication~\cite{magicube,dtcspmm,smat,flashsparse,accspmm}, and graph
traversal~\cite{berrybees}. All share a precondition: the kernel must be
reformulated so that its dominant work is expressible as matrix
multiplication. For memory-bound stencils this conversion is not profitable,
as the bottleneck is data supply rather than arithmetic~\cite{ourgpgpu25}.

\begin{txtblock}
\noindentparagraph{FFT-based stencil algorithms.}
For linear stencils, FFT-based repeated squaring computes the state
after many steps without evaluating the full space--time trajectory.
It needs asymptotically fewer operations than explicit time
stepping~\cite{ahmad2021fftstencil}. Recent work extends it to
inhomogeneous stencils~\cite{bentley2025fftstencil}, and
FlashFFTStencil maps it onto Tensor Cores~\cite{flashfftstencil}.
Whether a full application {supports} such compression depends on the
whole PDE. Source injection, nonlinear or coupled updates, and required
intermediate outputs limit it. In contrast, RECEM optimizes where
intermediate state resides during explicit time stepping. It preserves
every update and output and does not depend on linearity.

\noindentparagraph{Software pipelining and warp specialization.}
Overlapping data movement with computation is well established. Twill
derives optimal software-pipelining and warp-specialization schedules
for Tensor Core kernels such as FlashAttention~\cite{twill}. RECEM's
schedules (\Cref{sec:scheduling}) {use similar techniques}{. Our
contribution is instead} repurposing TMEM as a memory
tier for CUDA-core computation, {along} with the characterization and
execution model that {show} when and how it {improves performance}. A
Twill-style solver could choose among RECEM's schedules
automatically.
\end{txtblock}

\noindentparagraph{Tensor Memory.}
TMEM remains tightly coupled to MMA: \texttt{tcgen05}
accumulators reside in TMEM, while conventional load/store
instructions cannot access it~\cite{blackwellmicro}. Existing
Blackwell kernels use TMEM within Tensor-Core pipelines;
FlashAttention-4 additionally stages softmax state there to reduce
register pressure~\cite{zadouri2026flashattention}. In contrast,
\thiswork{} uses TMEM solely to retain CUDA-core stencil state,
with no Tensor Core in the dataflow.

\section{Conclusion}
\label{sec:concl}

In this paper, we presented {\thiswork}, a register-centered execution
model that repurposes Blackwell TMEM as a general-purpose memory tier for
CUDA-core workloads. Guided by our characterization of TMEM's collective,
asynchronous interface, {\thiswork} keeps active computation in registers
and retires inactive-but-live state to a selectable {back-end} memory tier. On
eight representative 2D and 3D stencils on NVIDIA GB200, the best
{\thiswork} realization outperforms the strongest eligible state-of-the-art
implementation in {15} of 16 FP32/FP64 comparisons, with geometric-mean
speedups of {$2.08\times$} in FP32 and {$1.53\times$} in FP64 and maximum
speedups of {$3.79\times$} and {$2.36\times$}, respectively. TMEM also
outperforms the register backend on {all four} 3D star radii in {FP32
and on three of four in FP64}, demonstrating that the additional memory tier extends the
temporal-blocking frontier when retained state creates register pressure.
{Registers remain preferable when the retained state fits
comfortably, and TMEM capacity bounds how far blocking can deepen.
Future work includes generating
retained-state maps automatically and extending RECEM to other
CUDA-core workloads whose live state exceeds the register file.}

\section*{Acknowledgments}
{This project was supported by JSPS \mbox{KAKENHI} Grant Number
25K15142.
This work was supported
by a startup fund from the Bellini College of Artificial Intelligence,
Cybersecurity and Computing at the University of South Florida.
This research was supported by the U.S. Department of Energy,
Office of Science, Advanced Scientific Computing Research (ASCR), under
contract \mbox{DE-AC02-06CH11357}. Y.~Tu was supported by award 1R01GM140316
from the US National Institutes of Health (NIH). }
This work used ChatGPT{,} Claude{, and Gemini} for language editing.

\bibliographystyle{ACM-Reference-Format}
\bibliography{reference}

\onecolumn
\appendix
\makeatletter
\begin{center}
{\@titlefont \@title\par}
\vspace{6pt}
{\@titlefont Appendix\par}
\end{center}
\makeatother
\vspace{12pt}
\begin{txtblock}
\renewcommand{\thesubsection}{A.\arabic{subsection}}

\subsection{Overall Performance at Exact-Fill Domains}
\label{app:exact-fill}

\Cref{fig:overall} keeps RECEM on the common $512^3$ and $16{,}384^2$
domains. Here, we instead run each RECEM configuration at its own
exact-fill domain. A tile of depth $T$ loses $2rT$ cells on each axis,
and the launcher covers the remaining valid region with whole tiles.
An exact-fill domain satisfies two conditions: on every axis, the valid
extent is {an integer} multiple of the tile's valid region, and the CTAs
form only full waves on the 152 SMs of GB200. Both conditions depend on
the tile shape, depth, and {concurrency}, so each configuration has its
own domain. Only valid-region cells are credited.

Each search ranks configurations on the common domains. We re-measure
every configuration within $10\%$ of the best {common-domain throughput} at its own exact-fill
domain and keep the fastest. \Cref{tab:exact-fill-domains} lists the
resulting domains. They are not volume-matched to the common domains:
the 3D domains hold $1.7$--$2.2\times$ the cells of $512^3$, and the 2D
domains {hold} $0.88$--$1.15\times$ the cells of $16{,}384^2$. The baselines
keep the domains of \Cref{fig:overall}. Among them, only EBISU's
cooperative 3D kernels use winner-specific shapes, which avoid
incomplete execution waves and match the volume of $512^3$ within
$0.1\%$. \Cref{tab:exact-fill-domains} lists them as well.

\begin{figure}[h]
\centering
\includegraphics[width=\textwidth]{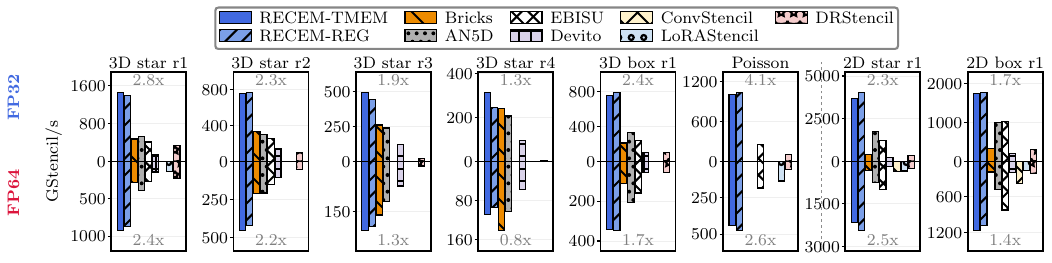}
\caption{Overall GB200 performance with RECEM at its exact-fill domains
(\Cref{tab:exact-fill-domains}). Baselines and conventions {follow}
\Cref{fig:overall}.}
\label{fig:overall-exact-fill}
\end{figure}

\begin{table}[h]
\centering
\caption{Domains of RECEM at exact fill and of EBISU in
\Cref{fig:overall,fig:overall-exact-fill}. --: unsupported.}
\label{tab:exact-fill-domains}
\footnotesize
\setlength{\tabcolsep}{5pt}
\begin{tabular}{lccc@{\hspace{12pt}}ccc}
\toprule
 & \multicolumn{3}{c}{FP32} & \multicolumn{3}{c}{FP64} \\
\cmidrule(lr){2-4}\cmidrule(lr){5-7}
Workload & RECEM-REG & RECEM-TMEM & EBISU & RECEM-REG & RECEM-TMEM & EBISU \\
\midrule
3D star r1 & $636{\times}696{\times}504$ & $636{\times}696{\times}504$ & $1008{\times}240{\times}555$ & $464{\times}680{\times}746$ & $680{\times}768{\times}500$ & $496{\times}240{\times}1128$ \\
3D star r2 & $680{\times}540{\times}746$ & $636{\times}696{\times}504$ & $1004{\times}236{\times}567$ & $680{\times}464{\times}746$ & $680{\times}540{\times}746$ & $496{\times}240{\times}1128$ \\
3D star r3 & $636{\times}696{\times}504$ & $636{\times}696{\times}504$ & -- & $772{\times}588{\times}627$ & $772{\times}588{\times}627$ & -- \\
3D star r4 & $592{\times}624{\times}754$ & $592{\times}624{\times}754$ & -- & $624{\times}656{\times}631$ & $624{\times}656{\times}631$ & -- \\
3D box r1 & $784{\times}620{\times}619$ & $784{\times}620{\times}619$ & $1016{\times}248{\times}533$ & $964{\times}536{\times}496$ & $964{\times}536{\times}496$ & $502{\times}246{\times}1087$ \\
Poisson & $604{\times}840{\times}496$ & $604{\times}840{\times}496$ & $1016{\times}248{\times}533$ & $964{\times}536{\times}496$ & $964{\times}536{\times}496$ & $500{\times}244{\times}1101$ \\
2D star r1 & $17040{\times}16400$ & $17040{\times}14352$ & $16{,}384^2$ & $16436{\times}16404$ & $16436{\times}18452$ & $16{,}384^2$ \\
2D box r1 & $16134{\times}14598$ & $16012{\times}17036$ & $16{,}384^2$ & $21510{\times}14346$ & $16136{\times}17032$ & $16{,}384^2$ \\
\bottomrule
\end{tabular}
\end{table}

\begin{table}[h]
\centering
\caption{Speedup of best RECEM over the strongest eligible baseline at
the common domains (\Cref{fig:overall}) and at exact fill
(\Cref{fig:overall-exact-fill}).}
\label{tab:exact-fill-speedup}
\footnotesize
\setlength{\tabcolsep}{6pt}
\begin{tabular}{lcc@{\hspace{12pt}}cc}
\toprule
 & \multicolumn{2}{c}{FP32} & \multicolumn{2}{c}{FP64} \\
\cmidrule(lr){2-3}\cmidrule(lr){4-5}
Workload & Common & Exact fill & Common & Exact fill \\
\midrule
3D star r1 & 2.52 & 2.76 & 1.91 & 2.36 \\
3D star r2 & 2.11 & 2.34 & 1.80 & 2.17 \\
3D star r3 & 1.74 & 1.89 & 1.13 & 1.28 \\
3D star r4 & 1.23 & 1.31 & 0.76 & 0.77 \\
3D box r1 & 2.06 & 2.37 & 1.49 & 1.68 \\
Poisson & 3.79 & 4.13 & 2.17 & 2.58 \\
2D star r1 & 2.25 & 2.34 & 2.36 & 2.47 \\
2D box r1 & 1.72 & 1.73 & 1.33 & 1.42 \\
\midrule
Geomean & 2.08 & 2.24 & 1.53 & 1.72 \\
\bottomrule
\end{tabular}
\end{table}

\Cref{fig:overall-exact-fill} and \Cref{tab:exact-fill-speedup} show
that exact fill raises every speedup. The geometric-mean speedups rise
from $2.08\times$ to $2.24\times$ in FP32 and from $1.53\times$ to
$1.72\times$ in FP64. FP64 3D star r4 remains the only workload where
Bricks is faster.

A memory-bound kernel is usually insensitive to how its tiles and waves
fill the SMs, since its bottleneck is device-memory bandwidth. RECEM
pushes temporally blocked stencils close to their compute bound. A
partial tile or a partial wave then leaves {SMs underutilized} and lowers
throughput. We list these results to show the frontier that RECEM
currently reaches. Keeping this performance on arbitrary domains is
future work.

\subsection{Overall Performance on B300}
\label{app:b300}

\begin{figure}[h]
\centering
\includegraphics[width=\textwidth]{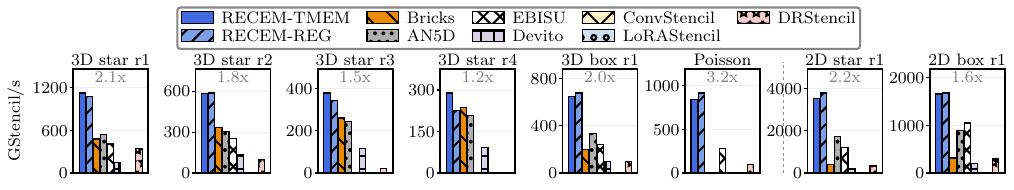}
\caption{Overall FP32 performance on B300, with the domains and
conventions of \Cref{fig:overall}.}
\label{fig:overall-b300}
\end{figure}

\Cref{fig:overall-b300} repeats the FP32 comparison of
\Cref{fig:overall} on B300. We omit FP64 because the native FP64 peak
of B300 is only 1.39~TFLOP/s. RECEM uses the FP32 configurations of
\Cref{tab:overall-temporal-depth}. The baselines keep the depths of
\Cref{tab:overall-temporal-depth}, except {that} EBISU {uses
$T=8$} on 2D star r1 and {$T=2$ on} Poisson{,} and AN5D
{uses $T=10$} on 2D box r1.

Best RECEM outperforms the strongest eligible baseline in all eight
workloads, with a geometric-mean speedup of $1.87\times$ and a maximum
of $3.24\times$ on Poisson, where only EBISU and DRStencil provide an
eligible kernel. TMEM outperforms REG on 3D star r1, r3, and r4 by
$4.3\%$, $10.6\%$, and $27.2\%$. At r2, the two backends tie, with TMEM
$0.2\%$ slower. REG outperforms TMEM on the low-order stencils by
$1$--$8\%$, where TMEM transfers cannot be amortized.

\subsection{Template Implementation Example}
\label{app:template}

{\Cref{lst:template-example,lst:template-primitives,lst:template-kernel}
show the TMEM transfers, the six primitives, and the kernel loop} of the 3D star kernel,
simplified from our implementation, with the primitive names of
\Cref{sec:programming-interface}. {The full kernel is
\texttt{stencils/3dstar/kernel.cuh} in our repository.}

{The} \texttt{{tm\_xfer}} {helper} {in \Cref{lst:template-example}} decomposes an $N$-word
transfer into \texttt{tcgen05.st} {or \texttt{tcgen05.ld}} instructions at compile time. Each
step takes the {largest aligned} power-of-two width that {fits} the remaining words,
{up to the tuned maximum} \texttt{MAXW}. {Slots start at multiples of $N$ columns, so
the alignment of a slot is the lowest set bit of $N$, at most 32.}

\begin{lstlisting}[caption={{TMEM store and load} of the 3D star kernel{,} simplified from our implementation.},
label={lst:template-example}]
constexpr int cmin(int a, int b) { return a < b ? a : b; }
constexpr int lowbit(int x) { return x & -x; }
constexpr int p2floor(int n) { int p = 1; while (2 * p <= n) p *= 2; return p; }

// One tcgen05.st and one tcgen05.ld of width W; likewise for W = 1, 2, 4, 16, 32.
template <int W> struct TmOp;
template <> struct TmOp<8> {
  __device__ static void st(uint32_t taddr, const uint32_t* v) {
    asm volatile("tcgen05.st.sync.aligned.32x32b.x8.b32 [%0], {%1,%2,%3,%4,%5,%6,%7,%8};"
                 :: "r"(taddr), "r"(v[0]), "r"(v[1]), "r"(v[2]), "r"(v[3]),
                    "r"(v[4]), "r"(v[5]), "r"(v[6]), "r"(v[7]) : "memory");
  }
  __device__ static void ld(uint32_t taddr, uint32_t* v) {
    asm volatile("tcgen05.ld.sync.aligned.32x32b.x8.b32 {%0,%1,%2,%3,%4,%5,%6,%7}, [%8];"
                 : "=r"(v[0]), "=r"(v[1]), "=r"(v[2]), "=r"(v[3]),
                   "=r"(v[4]), "=r"(v[5]), "=r"(v[6]), "=r"(v[7]) : "r"(taddr) : "memory");
  }
};

// N-word TMEM transfer, decomposed at compile time. ST selects store or load,
// COL is the column offset in the slot, and ALIGN is the column alignment of the slot.
template <int COL, int N, bool ST, int MAXW, int ALIGN>
__device__ void tm_xfer(uint32_t taddr, uint32_t* v) {
  if constexpr (N > 0) {
    constexpr int AL = (COL == 0) ? ALIGN : cmin(lowbit(COL), ALIGN);
    constexpr int W  = cmin(cmin(p2floor(N), AL), MAXW);
    if constexpr (ST) TmOp<W>::st(taddr + COL, v);
    else              TmOp<W>::ld(taddr + COL, v);
    tm_xfer<COL + W, N - W, ST, MAXW, ALIGN>(taddr, v + W);
  }
}
\end{lstlisting}

{The} \texttt{pack} {function} {in \Cref{lst:template-primitives}} maps the retained {cross sections}
of the register window to 32-bit transfer words{, and \texttt{unpack} restores them as
the first cross sections of the next window}. {Their} loop bounds are
template parameters, so the loops unroll fully and the index map
compiles to register renaming.
{The} \texttt{store\_commit} {and \texttt{load\_commit}} {primitive}{s select} the backend with \texttt{if constexpr},
and only {their} TMEM {branches issue} \texttt{tcgen05} instructions.
{Similarly,} \texttt{store\_sync} {and \texttt{load\_sync} wait} for all outstanding TMEM stores {and loads} of the
thread, so the completion token of \Cref{sec:programming-interface} is
implicit. {The listings use 32-bit words in all three backends, while our
implementation keeps REG and SMEM values in their original type.} A new application
replaces only \texttt{pack} and \texttt{unpack}.

\begin{lstlisting}[caption={{The six primitives of the 3D star kernel.}},
label={lst:template-primitives}]
// A value as 32-bit transfer words: one for FP32, two for FP64.
__device__ void to_words(uint32_t* p, float v)  { p[0] = __float_as_uint(v); }
__device__ void to_words(uint32_t* p, double v) { p[0] = __double2loint(v); p[1] = __double2hiint(v); }
__device__ void from_words(const uint32_t* p, float& v)  { v = __uint_as_float(p[0]); }
__device__ void from_words(const uint32_t* p, double& v) { v = __hiloint2double((int)p[1], (int)p[0]); }

// pack: the 2*RAD retained cross sections of the register window -> transfer words.
template <class REAL, int RAD, int RTX, int RTY, int RTZ>
__device__ void pack(const REAL (&w)[RTY][RTZ][RTX], uint32_t* p) {
  constexpr int P  = 2 * RAD;            // retained cross sections
  constexpr int A  = RTZ - 2 * RAD;      // first retained cross section in the window
  constexpr int CW = sizeof(REAL) / 4;   // 32-bit words per value (FP64: 2)
  #pragma unroll
  for (int c = 0; c < RTX; ++c)
    #pragma unroll
    for (int q = 0; q < RTY; ++q)
      #pragma unroll
      for (int s = 0; s < P; ++s)
        to_words(p + ((c * RTY + q) * P + s) * CW, w[q][A + s][c]);
}
// unpack: transfer words -> the first 2*RAD cross sections of the next window.
template <class REAL, int RAD, int RTX, int RTY, int RTZ>
__device__ void unpack(const uint32_t* p, REAL (&w)[RTY][RTZ][RTX]) {
  constexpr int P  = 2 * RAD;
  constexpr int CW = sizeof(REAL) / 4;
  #pragma unroll
  for (int c = 0; c < RTX; ++c)
    #pragma unroll
    for (int q = 0; q < RTY; ++q)
      #pragma unroll
      for (int s = 0; s < P; ++s)
        from_words(p + ((c * RTY + q) * P + s) * CW, w[q][s][c]);
}

// The memory tier is a template parameter; if constexpr selects the backend.
enum Tier { REG, SMEM, TMEM };
struct Slots {        // inactive state of one thread: N words per slot
  uint32_t  taddr;    // TMEM: lane base of the warp and first column
  uint32_t* smem;     // SMEM: region of the warp
  uint32_t* regs;     // REG: local array of the kernel
  int       lane;
};
template <Tier TIER, int N, int MAXW>
__device__ void store_commit(Slots& b, int slot, uint32_t* p) {
  if constexpr (TIER == TMEM) {
    tm_xfer<0, N, true, MAXW, cmin(lowbit(N), 32)>(b.taddr + slot * N, p);   // N TMEM columns per slot
  } else if constexpr (TIER == SMEM) {
    #pragma unroll
    for (int i = 0; i < N; ++i) b.smem[(slot * N + i) * 32 + b.lane] = p[i];
  } else {
    #pragma unroll
    for (int i = 0; i < N; ++i) b.regs[slot * N + i] = p[i];
  }
}
template <Tier TIER, int N, int MAXW>
__device__ void load_commit(Slots& b, int slot, uint32_t* p) {
  if constexpr (TIER == TMEM) {
    tm_xfer<0, N, false, MAXW, cmin(lowbit(N), 32)>(b.taddr + slot * N, p);
  } else if constexpr (TIER == SMEM) {
    #pragma unroll
    for (int i = 0; i < N; ++i) p[i] = b.smem[(slot * N + i) * 32 + b.lane];
  } else {
    #pragma unroll
    for (int i = 0; i < N; ++i) p[i] = b.regs[slot * N + i];
  }
}
template <Tier TIER>
__device__ void store_sync() {
  if constexpr (TIER == TMEM)
    asm volatile("tcgen05.wait::st.sync.aligned;" ::: "memory");
}
template <Tier TIER>
__device__ void load_sync() {
  if constexpr (TIER == TMEM)
    asm volatile("tcgen05.wait::ld.sync.aligned;" ::: "memory");
}
\end{lstlisting}

{\Cref{lst:template-kernel} uses the primitives in one CTA, in the order of
\Cref{lst:n5d-recem}. One warp allocates the TMEM columns with
\texttt{tcgen05.alloc} and releases them with \texttt{tcgen05.dealloc}.
Each warp accesses 32 of the 128 lanes (\Cref{sec:tmem_characterization}), so
four warps share the same columns, and each thread owns $T$ slots of $N$ words.
The input load, the stencil computation, and the dependencies in the
non-streaming dimensions (\Cref{sec:n5d-recem}) are omitted.}

\begin{lstlisting}[caption={{Kernel loop of the 3D star kernel using the primitives.}},
label={lst:template-kernel}]
constexpr int tm_cols(int n) { int p = 32; while (p < n) p *= 2; return p; }

// One CTA of 32 x NWARP threads. Each thread holds an RTX x RTY x RTZ register window
// and streams along z. The dependencies in x and y are omitted.
template <class REAL, int RAD, int T, int RTX, int RTY, int RTZ, int NWARP, Tier TIER, int MAXW>
__global__ void stencil(const REAL* in, REAL* out, int nz) {
  constexpr int A = RTZ - 2 * RAD;                              // cross sections per stream tile
  constexpr int N = 2 * RAD * RTX * RTY * (sizeof(REAL) / 4);   // words per slot: one temporal stage
  constexpr int NCOLS = tm_cols(T * N * (NWARP / 4));           // a power of two, at least 32
  const int lane = threadIdx.x, warp = threadIdx.y;

  // One warp allocates the TMEM columns of the CTA.
  __shared__ uint32_t tm_base;
  if constexpr (TIER == TMEM) {
    if (warp == 0) {
      asm volatile("tcgen05.alloc.cta_group::1.sync.aligned.shared::cta.b32 [%0], %1;"
                   :: "r"((uint32_t)__cvta_generic_to_shared(&tm_base)), "r"((uint32_t)NCOLS) : "memory");
      asm volatile("tcgen05.relinquish_alloc_permit.cta_group::1.sync.aligned;" ::: "memory");
    }
    __syncthreads();
  }

  // T slots per thread. Four warps cover the 128 lanes, so every four warps take T * N columns.
  extern __shared__ uint32_t smem_slots[];
  uint32_t regs[TIER == REG ? T * N : 1];
  Slots b;
  b.taddr = tm_base + (((warp & 3) * 32u) << 16) + (warp >> 2) * (T * N);
  b.smem  = smem_slots + warp * T * N * 32;
  b.regs  = regs;
  b.lane  = lane;
  init_slots<TIER, N, MAXW>(b, in);   // stage 0: the first 2*RAD input cross sections; others: zeros

  for (int z = RAD; z < nz - RAD; z += A) {      // stream tiles
    REAL stream[RTY][A][RTX];                    // new stream values, passed from stage to stage
    load_new_stream(in, z, stream);
    #pragma unroll
    for (int s = 0; s < T; ++s) {                // temporal stages
      REAL w[RTY][RTZ][RTX];                     // active register window
      uint32_t p[N];
      // Load phase
      load_commit<TIER, N, MAXW>(b, s, p);
      load_sync<TIER>();
      unpack<REAL, RAD, RTX, RTY, RTZ>(p, w);    // retained state -> cross sections [0, 2*RAD)
      append<RAD>(stream, w);                    // new stream values -> cross sections [2*RAD, RTZ)
      // Compute phase
      stencil_computation<RAD>(w, stream);       // A new cross sections, for the next stage
      // Store phase
      pack<REAL, RAD, RTX, RTY, RTZ>(w, p);      // cross sections [A, RTZ) -> retained state
      store_commit<TIER, N, MAXW>(b, s, p);
      store_sync<TIER>();
    }
    store_output(out, z, stream);
  }

  if constexpr (TIER == TMEM) {                  // one warp releases the columns
    __syncthreads();
    if (warp == 0)
      asm volatile("tcgen05.dealloc.cta_group::1.sync.aligned.b32 %0, %1;"
                   :: "r"(tm_base), "r"((uint32_t)NCOLS) : "memory");
  }
}
\end{lstlisting}

\end{txtblock}

\end{document}